\documentclass[lettersize,journal]{IEEEtran}
\IEEEoverridecommandlockouts
\usepackage{amsfonts,amsthm,amssymb}
\usepackage{amsmath}
\usepackage{array}
\usepackage{textcomp}
\usepackage{mathdots}
\usepackage{subfigure}
\usepackage{float}
\usepackage{enumerate}
\usepackage{tabularx}
\usepackage{stfloats}
\usepackage{url}
\usepackage{hyperref}
\usepackage{xcolor,soul,framed} 
\usepackage{pstricks}
\usepackage{verbatim}
\usepackage{graphicx}
\usepackage{epstopdf}
\usepackage{booktabs}
\usepackage{cite}
\usepackage{bm}
\usepackage[T1]{fontenc}
\usepackage{tikz}
\usepackage{wrapfig}
\usepackage{multirow}
\usepackage{algorithm}
\usepackage{algorithmic}
\allowdisplaybreaks
\begin{document}
\newtheorem{proposition}{Proposition}
\newtheorem{lemma}{Lemma}
\renewcommand{\algorithmicrequire}{\textbf{Input:}} 
\renewcommand{\algorithmicensure}{\textbf{Output:}}
\newtheorem{Definition}{Definition}
\newtheorem{Assumption}{Assumption}
\newtheorem{Theorem}{Theorem}
\newtheorem{Corollary}{Corollary}
\newtheorem{Proposition}{Proposition}
\newtheorem{Lemma}{Lemma}
\newtheorem{Remark}{Remark}

\title{Robust Transmission Optimization for Multi-RIS-Assisted Cell-Free Networks via Operator-Valued Free Probability}
\author{Jialong~Lu,~\IEEEmembership{Student Member,~IEEE,}
        Kai Wan,~\IEEEmembership{Member,~IEEE,} Ke Yin,~\IEEEmembership{Member,~IEEE,} and
        Robert~Caiming~Qiu,~\IEEEmembership{Fellow,~IEEE}
\thanks{J. Lu, K. Wan and R. C. Qiu are with the School of Electronic Information and Communications, Huazhong University of Science and Technology, Wuhan 430074, China (e-mail: \{jialong, kai\_wan, caiming\}@hust.edu.cn).}
\thanks{K. Yin is with the School of Mathematics and Sysyem Sciences, Wuhan University of Science and Technology, Wuhan 430081, China (e-mail: kyin@wust.edu.cn).}
}
\maketitle
\begin{abstract}
    This paper investigates robust transmission optimization in multi-RIS-assisted cell-free networks under uplink–downlink channel uncertainty. To address the challenges posed by non-centered channels, complex spatial correlations, and multi-link coupling in ergodic SINR analysis, an asymptotic deterministic equivalent expression for the user ergodic SINR is derived using operator-valued free probability theory under the Weichselberger channel model. The derived expression transforms expectations involving high-dimensional random matrices into a computationally tractable deterministic form. Based on this expression, a joint optimization problem for AP precoding and RIS phase configurations is formulated to maximize the minimum user ergodic SINR. To tackle the nonsmooth objective function and strong coupling among optimization variables, an alternating optimization algorithm is developed, employing the Moreau–Yosida approximation and exponential smoothing to solve the RIS phase and AP precoding subproblems, respectively. Corresponding approximation error bounds and approximate first-order stationarity conditions are also established. Numerical results demonstrate that the derived asymptotic expression closely matches Monte Carlo simulations. Compared with optimization based on finite-sample Monte Carlo estimation, the proposed method achieves a higher minimum user SINR while significantly reducing computational overhead. Furthermore, it consistently outperforms existing benchmark algorithms under different channel uncertainty levels and system configurations, demonstrating its effectiveness in enhancing transmission robustness and user fairness.
\end{abstract}


\section{Introduction}
\IEEEPARstart{C}{ell-free} wireless networks have been widely recognized as a promising architecture for achieving uniform wide-area coverage and improving the quality of service for geographically distributed users. Unlike conventional cellular networks, cell-free systems enable a large number of geographically distributed access points (APs) to cooperatively serve users without explicit cell boundaries, thereby mitigating the cell-edge effect and fully exploiting macro-diversity gains~\cite{shi2024ris}. To overcome the intercell interference, degraded cell-edge performance, and uneven coverage inherent in conventional co-located massive multiple-input multiple-output (MIMO) systems, cell-free massive MIMO deploys a large number of distributed APs throughout the service area and coordinates them through a central processing unit. This architecture allows multiple APs to jointly serve users over the same time-frequency resources, significantly improving cell-edge throughput and providing more uniform quality of service~\cite{shi2022decentralized,interdonato2019scalability,bjornson2019making,zhang2019cell,elhoushy2021cell,nayebi2017precoding,chen2020structured,papazafeiropoulos2020performance}. Nevertheless, in complex propagation environments characterized by severe blockage, insufficient scattering, or substantial path loss, distributed APs alone may still be unable to guarantee stable communication performance. Moreover, large-scale AP deployment entails considerable fronthaul overhead, energy consumption, and infrastructure cost~\cite{shi2022spatially}. 

Reconfigurable intelligent surfaces (RISs) employ numerous low-cost programmable elements to manipulate the amplitude and phase of incident electromagnetic waves, reconfiguring propagation without complex radio-frequency chains or active power amplifiers. This enables weak-signal coverage improvement, blocked-link enhancement, and multiuser interference suppression~\cite{wu2019towards,long2021active,liu2021reconfigurable}. In cell-free massive MIMO networks, controllable AP–RIS–user cascaded links compensate for direct-link attenuation, extend coverage, and improve spectral and energy efficiency with fewer additional APs. Existing studies address system architecture, channel acquisition, joint beamforming, and resource optimization~\cite{zhang2021joint,shi2022wireless,zhang2021beyond,yang2022channel,ge2022generalized,chaaaya2026ris}. Specifically, \cite{shi2022wireless} described a “3.5-layer” architecture comprising a central processing unit, APs, RISs, and users, and discussed multilayer cooperative signal processing. To address active–passive beamforming coupling, \cite{zhang2021joint} developed joint precoding to improve user quality of service and system sum rate. To handle the higher dimensionality and estimation overhead of cascaded channels, \cite{yang2022channel} and \cite{ge2022generalized} investigated multitime-scale and cooperative channel estimation, respectively, reducing training overhead and improving acquisition accuracy. Joint optimization of AP transmission, power allocation, and RIS phases can improve capacity, fairness, and energy efficiency over conventional cell-free and cellular networks~\cite{shi2022wireless,chaaaya2026ris}.

However, the aforementioned studies largely rely on accurate channel state information (CSI). In time-division duplexing (TDD) systems, downlink CSI is inferred from uplink estimates via channel reciprocity. Higher operating frequencies and larger antenna arrays complicate channel estimation and may amplify the impact of estimation errors. Moreover, a non-negligible interval typically separates uplink estimation and downlink transmission, during which slight user or scatterer movements, multipath phase and power variations, and dynamic blockage may alter propagation conditions. Consequently, the inferred downlink CSI may differ from the actual transmission channel. This mismatch is particularly pronounced in multi-RIS-assisted cell-free systems, where each user receives signals through multiple direct and RIS-reflected links, and uncertainty in any constituent link may propagate through cascaded channels, degrading coherent combining and multiuser interference suppression.

Existing imperfect-CSI approaches comprise four categories: worst-case designs with bounded uncertainty sets, probabilistic designs with stochastic errors and chance constraints, statistical-CSI or average-performance designs, and structured designs addressing specific sources such as channel aging and localization errors. Worst-case designs~\cite{shen2012distributed,zhou2020robust,yao2023robust,zhu2024robust,10871921,jafri2025robust,zheng2024energy} model the actual channel as the estimate plus an unknown error within a norm-bounded or ellipsoidal set. Specifically, \cite{shen2012distributed} studied multicell coordinated transmission; \cite{zhou2020robust,zhu2024robust,zheng2024energy} considered conventional RIS-, STAR-RIS-, and multifunctional-RIS-assisted systems, respectively; \cite{yao2023robust} jointly characterized direct- and cascaded-link uncertainty in RIS-assisted cell-free systems; and \cite{10871921} and \cite{jafri2025robust} applied similar models to AP cooperation and millimeter-wave hybrid transmission in cell-free networks. These designs guarantee performance against the worst realization within the prescribed set without requiring the error distribution.

In contrast, probabilistic designs~\cite{shen2012chance,zhao2021outage,zhou2023framework,zheng2024energy,ma2026beamforming} model random errors with known distributions or covariances and characterize reliability through SINR or rate outage probabilities. Reference~\cite{zhao2021outage} considered cross-dimensional error correlations; \cite{zhou2023framework,zheng2024energy} combined statistical CSI and probabilistic reliability requirements; and \cite{ma2026beamforming} characterized active-RIS-assisted cell-free channel estimation accuracy using complex Gaussian residual errors and their variances. Statistical designs directly characterize uncertainty through means, covariances, or conditional distributions. References~\cite{8694866,palhares2021robust,9316283,9814531} addressed stochastic CSI errors using conditional channel statistics, error covariances, average sum rate, and expected-rate lower bounds, respectively, while \cite{zhou2023framework} examined the average achievable rate under partial CSI. For source-specific uncertainty, \cite{wang2024robust} modeled the transmission-time channel conditioned on historical estimates and characterized aging-induced mismatch through posterior means and covariances. Reference~\cite{son2026robust} mapped localization errors to near-field channel-parameter errors, linking physical localization uncertainty to channel mismatch.

Despite advances in worst-case, probabilistic, and statistical robust design, limitations remain in multi-RIS-assisted cell-free networks. Probabilistic designs ensure reliability by constraining SINR or rate outage probabilities, but the resulting intractable chance constraints typically require safe convex or sample-based approximations, incurring approximation errors and computational overhead. Statistical designs commonly use channel means and covariances to replace stochastic metrics with average-power expressions, rate lower bounds, or other deterministic approximations, which may inadequately capture the high-dimensional coupling among distributed APs, multiple RIS-assisted cascaded links, and multiuser interference. In particular, tractable analytical expressions directly amenable to optimization remain unavailable for multi-RIS-assisted cell-free channels combining nonzero means, complex spatial correlations, and multiple matrix-product structures. To address this gap, we employ operator-valued free probability (OVFP) to derive an asymptotic deterministic equivalent of the user ergodic SINR that preserves non-centered channel characteristics, spatial correlations, and multi-link coupling without relying on loose performance lower bounds or finite-sample approximations. Based on this expression, we jointly optimize AP precoding and RIS phases to maximize the minimum user ergodic SINR. An alternating framework combines smoothing, accelerated gradient updates, and constraint projections to address the nonsmooth objective, strongly coupled variables, unit-modulus constraints, and AP transmit-power constraints, reducing stochastic expectation evaluation costs while balancing fairness and computational tractability.

\subsection{Contributions}
The main contributions of this paper can be summarized as follows:
\begin{itemize}
\item Operator-valued-free-probability-based analysis of channel uncertainty: To address the mismatch between the downlink CSI inferred from uplink channel estimation and the actual transmission channel in multi-RIS-assisted cell-free downlink communications, this paper derives an asymptotic deterministic equivalent for the user ergodic SINR based on operator-valued free probability theory. The derived result transforms the original performance metric involving expectations of high-dimensional random matrices into a computationally tractable deterministic expression, thereby providing a theoretical foundation for performance analysis and transmission design in multi-RIS-assisted cell-free systems under uplink–downlink channel uncertainty.
\item Joint transmission optimization for user fairness: Based on the derived OVFP expression, we develop a joint optimization algorithm for RIS phase configurations and AP precoding matrices to maximize the minimum user ergodic SINR. By exploiting the distinct structural characteristics of the two subproblems, Moreau–Yosida approximation and exponential smoothing are respectively employed to address the nonsmooth fairness objective. Furthermore, accelerated projected gradient updates, progressive smoothing, and warm-start strategies are integrated with a trust-region-based monotonic update mechanism. The corresponding approximation error bounds, approximate first-order stationarity conditions, objective-value convergence, and computational complexity are theoretically characterized.
\item Numerical validation of the asymptotic analysis and optimization performance: Numerical results validate the accuracy and computational efficiency of the derived OVFP expression against Monte Carlo simulations. At a matrix rank of $16$, OVFP-based optimization achieves SINR gains of approximately $1.5$ dB and $0.7$ dB over MC-40 and the method neglecting channel mismatch, respectively. Moreover, at an SNR of $-20$ dB and a channel perturbation strength of $1.2$, the proposed algorithm outperforms SGD-MM by approximately $1.0$–$1.8$ dB across two system configurations. In particular, for $K=6$ and $R=T=10$, it achieves SINR gains of $3.4$ dB, $5.1$ dB, and $8.2$ dB over GA-SQP, IPM, and SQP-RZF, respectively, demonstrating its effectiveness in enhancing transmission robustness and user fairness. 
\end{itemize}

\subsection{Organization}
The remainder of this paper is organized as follows. Section II presents the system model for the multi-RIS-assisted cell-free network and formulates the max-min ergodic SINR optimization problem. Section III conducts an asymptotic performance analysis based on operator-valued free probability theory and derives an asymptotic expression for the user ergodic SINR. Section IV develops an alternating optimization algorithm for the RIS phase configurations and AP precoding matrices. Section V presents numerical results to validate the derived theoretical analysis and evaluate the performance of the proposed algorithm. Finally, Section VI concludes.

\subsection{Notations}
The imaginary unit is denoted by $j$. The magnitude, real part, and imaginary part of a complex number are represented by $|\cdot|$, $\mathcal{R}(\cdot)$ and $\mathcal{I}(\cdot)$ respectively. Unless explicitly specified, lowercase and uppercase boldface letters denote vectors and matrices, respectively. The conjugate transpose, conjugate, and transpose of $\mathbf{A}$ are written as $\mathbf{A}^H$, $\mathbf{A}^*$ and $\mathbf{A}^T$, respectively. $\text{diag}\{\cdot\}$ denotes either extracting the diagonal entries of a matrix or constructing a diagonal matrix from the given entries and $\text{blkdiag}\{\cdot\}$ denotes constructing a block-diagonal matrix. $\mathbf{A}_{i:j,k:l}$ denotes the submatrix of $\mathbf{A}$ formed by its $i$-th through $j$-th rows and $k$-th through $l$-th columns.

\section{System Model and Problem Formulation}\label{Section2}

\subsection{ Signal Model}

\begin{figure}[htbp]
  \centering
  \includegraphics[width=0.9\linewidth]{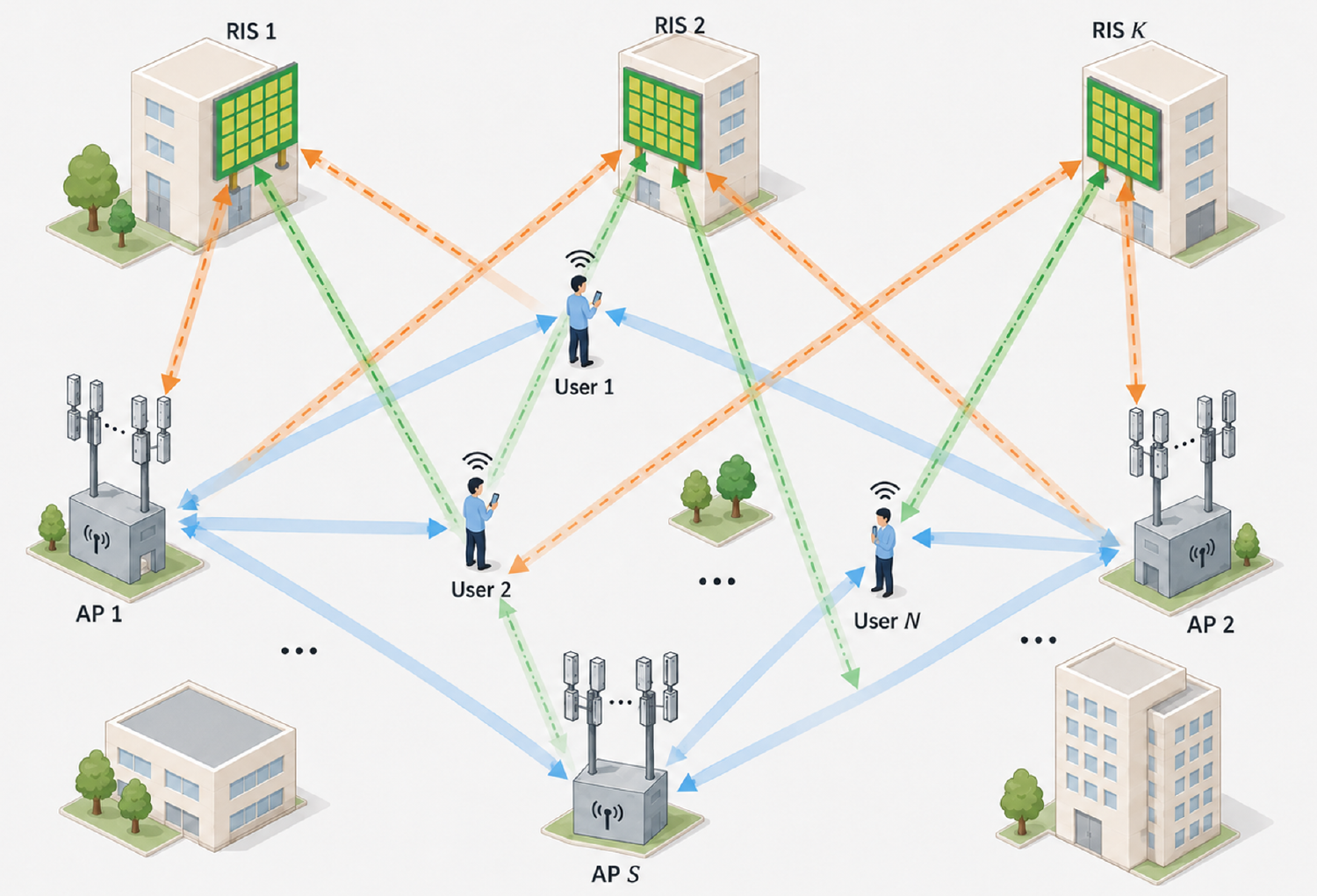}
  \caption{Multi-RIS-assisted cell-free communication system.}
  \label{F1}
\end{figure}

As illustrated in Fig.~\ref{F1}, we consider a multi-RIS-assisted cell-free multi-user downlink communication system. The system consists of $S$ APs, each equipped with $R$ transmit antennas. In addition, $K$ reconfigurable intelligent surfaces are deployed to assist the downlink transmission, where each RIS comprises $L$ reflecting elements. These APs jointly serve $N$ users, each equipped with $T$ receive antennas.

We assume a user-centric cell-free topology, where each user is served only by a subset of the APs and RISs. To characterize the serving relationship between AP and users, we define the binary topology variable $a_{s,n}$ as
\begin{equation}
    \label{eq1}
    a_{s,n}=
    \begin{cases}
        1, & \text{if AP } s \text{ serves user } n,\\
        0, & \text{otherwise}.
    \end{cases}
\end{equation}
Accordingly, the global topology matrix is given by $\mathbf{\mathcal{A}}=[a_{s,n}]\in\{0,1\}^{S\times N}$. Based on $\mathcal{A}$, the set of APs serving user $n$ is defined as $\mathcal{S}_n=\{s\mid a_{s,n}=1\}$. Similarly, let $\mathcal{K}_n  = \{\kappa(1,n),\kappa(2,n),\cdots , \kappa(K_n,n)\}\subseteq \{1,2,\cdots , K\}$ denote the set of indices of RISs serving user $n$, where $|\mathcal{K}_n|=K_n$. The transmit signal of AP $s$ is expressed as $\mathbf{x}_s=\sum_{n=1}^N\mathbf{W}_{s,n}\mathbf{b}_n$, where $\mathbf{W}_{s,n} \in \mathbb{C}^{R \times d}$ denotes the precoding matrix designed at AP $s$ for user $n$, with $\mathbf{W}_{s,n}=\mathbf{0}^{R \times d} $ if $a_{s,n}=0$. In addition, $\mathbf{b}_n\in\mathbb{C}^{d}$ represents the data symbol vector intended for user $n$, with $\mathbb{E}[\mathbf{b}_n\mathbf{b}_n^H]=\mathbf{I}_d$. The data symbols intended for different users are assumed to be mutually independent, satisfying $\mathbb{E}\{\mathbf{b}_i\mathbf{b}_j^{H}\}=\mathbf{0} \ \text{for} \ i\neq j$. Therefore, the received signal at the user $n$ can be expressed as~\eqref{eq2}, where $\mathbf{F}_{0,s,n}\in\mathbb{C}^{T \times R}$ denotes the direct channel from AP $s$ to user $n$, $\mathbf{F}_{s,k}\in\mathbb{C}^{L \times R}$ denotes the channel from AP $s$ to the $k$-th RIS, $\mathbf{G}_{k,n}\in\mathbb{C}^{T\times L}$ denotes the channel from the $k$-th RIS to user $n$, $\mathbf{\Theta}_k=\text{diag}(e^{j\theta_1^k},e^{j\theta_2^k},\cdots,e^{j\theta_L^k})\in\mathbb{C}^{L\times L}$ denotes the phase-shift matrix of the $k$-th RIS, and $\mathbf{z}_n\sim \mathcal{CN}(\mathbf{0},\sigma_n^2\mathbf{I}_T)$ is the additive white Gaussian noise (AWGN) at the user $n$
\begin{figure*}[!htbp]
    \begin{equation}
    \label{eq2}
        \begin{aligned}
            \mathbf{y}_n &= \sum_{s \in \mathcal{S}_n}
            (\mathbf{F}_{0,s,n}+\sum_{k\in \mathcal{K}_n}\mathbf{G}_{k,n}\mathbf{\Theta}_k\mathbf{F}_{s,k})\mathbf{x}_s+\mathbf{z}_n\\
            &=\underbrace{\sum_{s \in \mathcal{S}_n}(\mathbf{F}_{0,s,n}+\sum_{k\in \mathcal{K}_n}\mathbf{G}_{k,n}\mathbf{\Theta}_k\mathbf{F}_{s,k})\mathbf{W}_{s,n}\mathbf{b}_n}_{\text{desired signal}}
            +\underbrace{\sum_{s \in \mathcal{S}_n}\sum_{i\neq n }(\mathbf{F}_{0,s,n}+\sum_{k\in \mathcal{K}_n}\mathbf{G}_{k,n}\mathbf{\Theta}_k\mathbf{F}_{s,k})\mathbf{W}_{s,i}\mathbf{b}_i}_{\text{inter-user interference}} + \mathbf{z}_n
        \end{aligned}
    \end{equation}
    \medskip
    \hrule
\end{figure*}

\subsection{Channel Model}

Existing studies on RIS-assisted cell-free systems commonly characterize MIMO channels using spatially correlated Kronecker channel models. Such models describe channel correlation through the Kronecker product of the transmit- and receive-side spatial correlation matrices, which inherently assumes that the spatial correlation structures at the two link ends are separable~\cite{8838792}. However, in practical propagation environments, complex joint coupling often exists between the eigenmodes at the transmitter and receiver. This issue becomes more pronounced in multi-RIS-assisted cell-free systems, where signals may propagate through both direct links and multiple RIS-reflected links, leading to richer propagation paths and more complex scattering conditions. Consequently, the conventional Kronecker model may fail to accurately capture the joint spatial correlation between the eigenmodes at both link ends.

To overcome this limitation, the Weichselberger MIMO stochastic channel model was proposed in~\cite{1576533}. This model explicitly characterizes the joint coupling relationship between the transmit- and receive-side eigenmodes. For a general MIMO channel matrix, its Weichselberger representation can be written as
\begin{equation}
    \label{eq3}
    \mathbf{H}=\mathbf{U}_{r}(\mathbf{\Omega}^{1/2} \odot \mathbf{G})\mathbf{U}_{t}^{H},
\end{equation}
where $\mathbf{U}_{r}$ and $\mathbf{U}_{t}$ denote the receive- and transmit-side spatial eigenbasis matrices, respectively, and $\odot$ represents the Hadamard product. The matrix $\mathbf{\Omega}^{1/2}$ represents the coupling matrix, which describes the joint spatial coupling structure between the eigenmodes at the two link ends, while $\mathbf{G}$ denotes the instantaneous small-scale random fading matrix in the eigenmode domain.

During the interval between uplink estimation and downlink transmission, the mechanisms discussed in Section I perturb the reciprocity-based CSI. On this short time scale, the spatial eigenbases and coupling matrix vary more slowly than the small-scale fading. We therefore decompose the actual eigenmode-domain fading matrix $\mathbf{G}_{\mathrm{true}}$ into an estimated component $\bar{\mathbf{G}}$ and an error component $\widetilde{\mathbf{G}}$ as

\begin{equation}
    \label{eq4}
    \mathbf{G}_{\mathrm{true}}=\bar{\mathbf{G}}+\epsilon \widetilde{\mathbf{G}},
\end{equation}
where $\epsilon$ denotes the intensity of the random perturbation. Accordingly, the actual downlink channel can be modeled as
\begin{equation}
    \label{eq5}
    \begin{aligned}
        \mathbf{H}_{\mathrm{true}}&=\mathbf{U}_{r}(\mathbf{\Omega}^{1/2}\odot(\bar{\mathbf{G}}+\epsilon \widetilde{\mathbf{G}}))\mathbf{U}_{t}^{H} \\
        &=\mathbf{H}_{\mathrm{est}} + \epsilon\mathbf{U}_{r}(\mathbf{\Omega}^{1/2}\odot\widetilde{\mathbf{G}})\mathbf{U}_{t}^{H},
    \end{aligned}
\end{equation}
where $\mathbf{H}_{\mathrm{est}}$ denotes the deterministic component determined by the estimated downlink channel. Therefore, the channel components in~\eqref{eq2} can be obtained as
\begin{equation}
    \label{eq6}
    \begin{aligned}
        \mathbf{G}_{k,n} &= \bar{\mathbf{G}}_{k,n} + \widetilde{\mathbf{G}}_{k,n}  \\
        &= \bar{\mathbf{G}}_{k,n} + \epsilon\mathbf{U}_{k,n}(\mathbf{M}_{k,n}\odot\widetilde{\mathbf{X}}_{k,n})\mathbf{V}_{k,n}^H,
    \end{aligned}
\end{equation}
\begin{equation}
    \label{eq7}
    \begin{aligned}
        \mathbf{F}_{s,k} &= \bar{\mathbf{F}}_{s,k} + \widetilde{\mathbf{F}}_{s,k} \\
        &= \bar{\mathbf{F}}_{s,k} + \epsilon\mathbf{W}_{s,k}(\mathbf{N}_{s,k}\odot\widetilde{\mathbf{Y}}_{s,k})\mathbf{S}_{s,k}^H,
    \end{aligned}
\end{equation}
\begin{equation}
    \label{eq8}
    \begin{aligned}
        \mathbf{F}_{0,s,n} &= \bar{\mathbf{F}}_{0,s,n} + \widetilde{\mathbf{F}}_{0,s,n} \\
        &= \bar{\mathbf{F}}_{0,s,n} + \epsilon\mathbf{P}_{0,s,n}(\mathbf{O}_{0,s,n}\odot\widetilde{\mathbf{Z}}_{0,s,n})\mathbf{T}_{0,s,n}^H,
    \end{aligned}
\end{equation}
where $\bar{\mathbf{G}}_{k,n}$, $\bar{\mathbf{F}}_{s,k}$ and $\bar{\mathbf{F}}_{0,s,n}$ denote the deterministic components. And the error components are captured by $\widetilde{\mathbf{G}}_{k,n}$, $\widetilde{\mathbf{F}}_{s,k}$ and $\widetilde{\mathbf{F}}_{0,s,n}$, where $\mathbf{U}_{k,n}$, $\mathbf{V}_{k,n}$, $\mathbf{W}_{s,k}$, $\mathbf{S}_{s,k}$, $\mathbf{P}_{0,s,n}$ and $\mathbf{T}_{0,s,n}$ are deterministic unitary matrices. The deterministic matrices $\mathbf{M}_{k,n}$, $\mathbf{N}_{s,k}$ and $\mathbf{O}_{0,s,n}$ represent the coupling-amplitude profiles of $\widetilde{\mathbf{G}}_{k,n}$, $\widetilde{\mathbf{F}}_{s,k}$ and $\widetilde{\mathbf{F}}_{0,s,n}$, respectively, each having non-negative real elements. The entries of $\widetilde{\mathbf{X}}_{k,n} \in \mathbb{C}^{T\times L}$, $\widetilde{\mathbf{Y}}_{s,k}\in \mathbb{C}^{L\times R}$ and $\widetilde{\mathbf{Z}}_{0,s,n}\in \mathbb{C}^{T\times R}$ are independent and identically distributed (i.i.d.) complex Gaussian random variables, i.e.,  $[\widetilde{\mathbf{X}}_{k,n}]_{i,j}\sim\mathcal{CN}(0,1/L)$, $[\widetilde{\mathbf{Y}}_{s,k}]_{i,j}\sim\mathcal{CN}(0,1/R)$ and $[\widetilde{\mathbf{Z}}_{0,s,n}]_{i,j}\sim\mathcal{CN}(0,1/R)$. For notational convenience, throughout the subsequent derivations, $\overline{\mathbf{A}}$ and $\widetilde{\mathbf{A}}$ denote the deterministic and random components of arbitrary matrix $\mathbf{A}$, respectively.
\subsection{Problem Formulation}

Our objective is to maximize the minimum ergodic SINR among all users by jointly optimizing the precoding matrices and the RIS phase-shift matrices. Assuming that the user association matrix $\mathcal{A}$ is available, we define
\begin{equation}
    \label{eq9}
    \mathbf{h}_{i,j} = \sum_{s \in \mathcal{S}_i}(\mathbf{F}_{0,s,i}+\sum_{k\in \mathcal{K}_i}\mathbf{G}_{k,i}\mathbf{\Theta}_k\mathbf{F}_{s,k})\mathbf{W}_{s,j}.
\end{equation}
Then, the ergodic SINR of user $n$ can be expressed as
\begin{equation}
    \label{eq10}
    \overline{\mathrm{SINR}}_n\ = \frac{1}{T}\mathbb{E}_{\widetilde{\mathcal{H}}}[\text{Tr}(\mathbf{h}_{n,n}\mathbf{h}_{n,n}^H(\sigma_n^2\mathbf{I}+\sum_{i \neq n}\mathbf{h}_{n,i}\mathbf{h}_{n,i}^H)^{-1})],
\end{equation}
where  $\widetilde{\mathcal{H}}$ denotes the collection of random channel uncertainty components defined in \eqref{eq6}–\eqref{eq8}, and $\mathbb{E}_{\widetilde{\mathcal{H}}}[\cdot]$ denotes the expectation over their joint distribution conditioned on the available channel estimates. Accordingly, the joint optimization problem can be formulated as
\begin{equation}
    \label{eq11}
    \begin{aligned}
        \max_{\mathbf{\Theta}_1,\mathbf{\Theta}_2,\cdots,\mathbf{\Theta}_K,\mathbf{W}}\min_{n}&\overline{\mathrm{SINR}}_n\ \\
        \text{s.t.}& \text{Tr}(\mathbf{W}\mathbf{W}^H) \leq P,
    \end{aligned}
\end{equation}
where $\mathbf{W}=[\mathbf{W}_{s,n}]_{s=1,n=1}^{S,N}$, and $P$ denotes the total transmit power budget of all APs. Problem \eqref{eq11} is a nonconvex stochastic optimization problem with a max–min objective, aiming to maximize the minimum ergodic SINR among all users under channel uncertainty. And it is challenging because the ergodic SINR involves high-dimensional expectations of nonlinear matrix functions, the max–min objective is nonsmooth, and the RIS phases and AP precoders are strongly coupled subject to nonconvex unit-modulus constraints and the transmit-power budget.

\section{Derivation of Ergodic SINR of The System}

In this section, to avoid explicit random expectation evaluation, we reformulate the ergodic SINR and derive its asymptotic deterministic equivalent via OVFP. Specifically, we consider the large-dimensional regime in which $T$, $L$, and $R$ simultaneously tend to infinity, with $T/L$ and $L/R$ remaining finite and nonzero constants. 

\subsection{Equivalent Reformulation}
For~\eqref{eq10}, directly deriving its Cauchy transform is challenging. Therefore,   we introduce the following auxiliary function
\begin{equation}
    \label{eq12}
    R_n(\eta) = \mathbb{E}[\text{log}(|\sigma_n^2\mathbf{I}+\eta\mathbf{h}_{n,n}\mathbf{h}_{n,n}^H+\sum_{i \neq n}\mathbf{h}_{n,i}\mathbf{h}_{n,i}^H|)].
\end{equation}
Then, the ergodic SINR of user $n$ can be obtained as
\begin{equation}
    \label{eq13}
    \overline{\mathrm{SINR}}_n\ = \frac{1}{T}\frac{dR_n(\eta)}{d\eta}|_{\eta=0}.
\end{equation}
Furthermore, by exploiting the relationship between the Cauchy transform and the Shannon transform, we have
\begin{equation}
    \label{eq14}
    R_n(\eta) = T\log\sigma_n^2 + T\int_0^{\frac{1}{\sigma_n^2}}\frac{1}{t} + \frac{1}{t^2}g_{\mathbf{B}_n}(-\frac{1}{t})dt,
\end{equation}
where $\mathbf{B}_n = \eta\mathbf{h}_{n,n}\mathbf{h}_{n,n}^H+\sum_{i \neq n}\mathbf{h}_{n,i}\mathbf{h}_{n,i}^H$ and $g_{\mathbf{B}_n}$ denotes the Cauchy transform of $\mathbf{B}_n$. Through the above transformation, the computation of the users' ergodic SINR in the original problem is further converted into the derivation of the Cauchy transform of the $\mathbf{B}_n$. 

\subsection{Derivation of Cauchy Transform}

Let $\mathbf{\mathcal{A}}_n^\eta = \text{diag}(\mathbf{\mathcal{A}}_{1:S,n})\mathbf{\mathcal{A}}\text{diag}(\mathbf{q_n})$, where $\mathbf{q_n}\in\mathbb{R}^{N}$ is a vector whose $n$-th entry is $\sqrt{\eta}$, while all the other entries are equal to 1. In this way, a local topology matrix can be obtained, which only contains the service APs associated with user $n$ and the corresponding interfering-user information. Meanwhile, we define $\mathbf{G}_n = [\mathbf{I}_T,\mathbf{G}_{\kappa(1,n),n},\mathbf{G}_{\kappa(2,n),n},\cdots,\mathbf{G}_{\kappa(K_n,n),n}]$, $\mathbf{\Theta} = \text{blkdiag}\{\mathbf{I}_T,\mathbf{\Theta}_{\kappa(1,n)},\mathbf{\Theta}_{\kappa(2,n)},\cdots,\mathbf{\Theta}_{\kappa(K_n,n)}\}$, and $\mathbf{F}_n = [\mathbf{F}_{0,n}^H,\mathbf{F}_{\kappa(1,n)}^H,\mathbf{F}_{\kappa(2,n)}^H,\cdots,\mathbf{F}_{\kappa(K_n,n)}^H]^H$, where $\mathbf{F}_{0,n}=[\mathbf{F}_{0,1,n},\mathbf{F}_{0,2,n},\cdots,\mathbf{F}_{0,S,n}]$, $\mathbf{F}_{k}=[\mathbf{F}_{1,k},\mathbf{F}_{2,k},\cdots,\mathbf{F}_{S,k}]$. Then $\mathbf{B}_n$ can be further expressed as $\mathbf{G}_{n\mathbf{\Theta}}\mathbf{F}_{n\mathbf{V}}\mathbf{F}_{n\mathbf{V}}^H\mathbf{G}_{n\mathbf{\Theta}}^H$, where $\mathbf{G}_{n\mathbf{\Theta}}=\mathbf{G}_n\mathbf{\Theta}$, $\mathbf{F}_{n\mathbf{V}}=\mathbf{F}_n\mathbf{V}_n$ and $\mathbf{V}_n = \mathbf{W}\odot(\mathbf{\mathcal{A}}_n^\eta\otimes\mathbf{1}_{R\times d})$.

Since both $\mathbf{G}_{n\mathbf{\Theta}}$ and $\mathbf{F}_{n\mathbf{V}}$ are non-centered random matrices with complicated spatial correlation structures, they cannot be directly treated as free variables under the classical free probability framework. To address this issue, we first employ Anderson's linearization method~\cite{BelinschiMaiSpeicher+2017+21+53} for random matrices and construct a linearization matrix $\mathbf{L}_n$ associated with $\mathbf{B}_n$, given by
\begin{equation}
    \label{eq15}
    \mathbf{L}_n =
        \begin{bmatrix}
            \mathbf{0} 
            & \mathbf{0} 
            & \mathbf{0} 
            & \mathbf{G}_{n\boldsymbol{\Theta}} \\

            \mathbf{0} 
            & \mathbf{0} 
            & \mathbf{F}_{n\mathbf{V}} 
            & -\mathbf{I}_{(T+K_nL)} \\

            \mathbf{0} 
            & \mathbf{F}_{n\mathbf{V}}^{H} 
            & -\mathbf{I}_{Nd} 
            & \mathbf{0} \\

            \mathbf{G}_{n\boldsymbol{\Theta}}^{H} 
            & -\mathbf{I}_{(T+K_nL)} 
            & \mathbf{0} 
            & \mathbf{0}
        \end{bmatrix}.
\end{equation}
\begin{Lemma}
    For a Hermitian polynomial $\mathbf{P} = \mathbf{X}_1\mathbf{X}_2\cdots\mathbf{X}_N$, it can be linearized as
    \begin{equation}
        \label{eq16}
        \mathbf{L}_{\mathbf{P}} = 
        \begin{bmatrix}
            \
            & \ 
            & \
            & \mathbf{X}_1\\

            \
            & \
            & \mathbf{X}_2
            & -\mathbf{I} \\

            \
            & \iddots
            & \iddots
            & \ \\

            \mathbf{X}_N
            & -\mathbf{I}
            & \
            & \
        \end{bmatrix},
    \end{equation}
\end{Lemma}
Based on \eqref{eq6}-\eqref{eq8}, $\mathbf{L}_n$ can be decomposed into a deterministic component $\overline{\mathbf{L}}_n$ and a random component $\widetilde{\mathbf{L}}_n$. The random component can be written as
\begin{equation}
    \label{eq17}
    \widetilde{\mathbf{L}}_n=
        \begin{bmatrix}
            \mathbf{0} 
            & \mathbf{0} 
            & \mathbf{0} 
            & \widetilde{\mathbf{G}}_{n\boldsymbol{\Theta}} \\

            \mathbf{0} 
            & \mathbf{0} 
            & \widetilde{\mathbf{F}}_{n\mathbf{V}} 
            & \mathbf{0} \\

            \mathbf{0} 
            & \widetilde{\mathbf{F}}_{n\mathbf{V}}^{H} 
            & \mathbf{0} 
            & \mathbf{0} \\

            \widetilde{\mathbf{G}}_{n\boldsymbol{\Theta}}^{H} 
            & \mathbf{0} 
            & \mathbf{0} 
            & \mathbf{0}
        \end{bmatrix}.
\end{equation}
Since $\widetilde{\mathbf{L}}_n$ is not a Wigner-type matrix composed of fully independent and identically distributed entries, we further introduce the operator-valued Cauchy transform and project the conditional expectation onto a suitable block-diagonal operator algebra $\mathcal{D}$, i.e.,
\begin{equation}
    \label{eq18}
    g_{\mathbf{L}_n}^{\mathcal{D}}(\Lambda(z))= \mathbb{E}_{\mathcal{D}}[(\Lambda(z)-\mathbf{L}_n)^{-1}],
\end{equation}
where $\mathbb{E}_{\mathcal{D}}$ denotes the conditional expectation from the full matrix algebra $\mathcal{M}$ onto $\mathcal{D}$, i.e., it takes the expectation only over the components associated with $\mathcal{D}$, and $\Lambda(z) \in \mathcal{M}$. To represent $\widetilde{\mathbf{L}}_n$ as an operator-valued semicircular random variable over $\mathcal{D}$, the algebra $\mathcal{D}$ must be closed under the second-order covariance mapping induced by the random component. That is, for any $\mathbf{A} \in \mathcal{D}$, it should satisfy $\mathbb{E}_{\mathcal{D}}(\widetilde{\mathbf{L}}_n\mathbf{A}\widetilde{\mathbf{L}}_n) \in \mathcal{D}$. Partition $\mathbf{A}$ according to the same block structure as $\widetilde{\mathbf{L}}_n$. Since the random channel blocks associated with different APs and RISs are mutually independent, their cross second-order moments vanish. Therefore, we have 
\begin{equation}
    \label{eq19}
    \mathbb{E}_{\mathcal D}[\widetilde{\mathbf L}_n\mathbf A\widetilde{\mathbf L}_n]=\text{blkdiag}\{\mathbf a_1,\mathbf a_2,\mathbf a_3,\mathbf a_4\},
\end{equation}
where $\mathbf{a}_1=\mathbb{E}[\widetilde{\mathbf{G}}_{n\Theta}\mathbf{A}_{4,4}\widetilde{\mathbf{G}}_{n\Theta}^H]$, $\mathbf{a}_2=\text{blkdiag}\{\sum_{s=1}^{S}\mathbb{E}[\widetilde{\mathbf{F}}_{0,s,n}\\\mathbf{v}_{n,s}\mathbf{A}_{3,3}\mathbf{v}_{n,s}^H\widetilde{\mathbf{F}}_{0,s,n}^H],\sum_{s=1}^{S}\mathbb{E}[\widetilde{\mathbf{F}}_{s,\kappa(1,n)}\mathbf{v}_{n,s}\mathbf{A}_{3,3}\mathbf{v}_{n,s}^H\widetilde{\mathbf{F}}_{s,\kappa(1,n)}^H]\\,\cdots,\sum_{s=1}^{S}\mathbb{E}[\widetilde{\mathbf{F}}_{s,\kappa(K_n,n)}\mathbf{v}_{n,s}\mathbf{A}_{3,3}\mathbf{v}_{n,s}^H\widetilde{\mathbf{F}}_{s,\kappa(K_n,n)}^H]\}$, $\mathbf{a}_3= \mathbb{E}[\\ \widetilde{\mathbf{F}}_{n\mathbf{V}}^H\mathbf{A}_{2,2}\widetilde{\mathbf{F}}_{n\mathbf{V}}]$, and $\mathbf{a}_4=\text{blkdiag}\{\mathbf{0}_T,\mathbb{E}[\mathbf{\Theta}_{\kappa(1,n)}^H\widetilde{\mathbf{G}}_{\kappa(1,n),n}^H\\\mathbf{A}_{1,1}\widetilde{\mathbf{G}}_{\kappa(1,n),n}\mathbf{\Theta}_{\kappa(1,n)}],\cdots, \mathbb{E}[\mathbf{\Theta}_{\kappa(K_n,n)}^H\widetilde{\mathbf{G}}_{\kappa(K_n,n),n}^H\mathbf{A}_{1,1}\\\widetilde{\mathbf{G}}_{\kappa(K_n,n),n}\mathbf{\Theta}_{\kappa(K_n,n)}]\}$. Here, $\mathbf{A}_{i,j}$ denotes the $(i,j)$-th matrix block of $\mathbf{A}$ and $\mathbf{v}_{n,s} \in \mathbb{C}^{R\times Nd}$, $[\mathbf{v}_{n,1}^H,\cdots,\mathbf{v}_{n,S}^H]^H = \mathbf{V}_n$. Accordingly, the operator algebra $\mathcal{D}$ can be chosen as
\begin{equation}
    \label{eq20}
    \mathcal D=\text{blkdiag}\{\bm{\mathcal B},\bm{\mathcal C},\hat{\bm{\mathcal C}},\hat{\bm{\mathcal B}}\},
\end{equation}
where $\bm{\mathcal{B}}\in \mathbb{C}^{T\times T}$, $\hat{\bm{\mathcal{C}}}\in \mathbb{C}^{Nd\times Nd}$, $\bm{\mathcal{C}}=\text{blkdiag}\{\bm{\mathcal{C}}_0,\cdots,\bm{\mathcal{C}}_{K_n}\}$, and $\hat{\bm{\mathcal{B}}}=\text{blkdiag}\{\hat{\bm{\mathcal{B}}}_0,\cdots,\hat{\bm{\mathcal{B}}}_{K_n}\}$. Here, $\bm{\mathcal{C}}_0$ and $\hat{\bm{\mathcal{B}}}_0$ are $T\times T$ submatrices, while $\bm{\mathcal{C}}_k$ and $\hat{\bm{\mathcal{B}}}_k$ are $L\times L$ submatrices for $(k>0)$. Therefore, for any $\mathbf{X} \in \mathcal{M}$, we have
\begin{equation}
    \label{eq21}
    \begin{aligned}
        &\mathbb{E}_{\mathcal{D}}[\mathbf{X}]=\text{blkdiag}\{\mathbb{E}[\mathbf{X}_{1:T,1:T}],\mathbb{E}[\mathbf{X}_{T+1:2T,T+1:2T}],\\ 
        &\mathbb{E}[\mathbf{X}_{2T+1:2T+L,2T+1:2T+L}],\cdots,\mathbb{E}[\mathbf{X}_{a+1:a+Nd,a+1:a+Nd}],\\
        &\mathbb{E}[\mathbf{X}_{b+1:b+T,b+1:b+T}],\cdots,\mathbb{E}[\mathbf{X}_{c+1:c+L,c+1:c+L}]\},
    \end{aligned}
\end{equation}
where $a = 2T+K_nL$, $b = 2T+K_nL+Nd$, $c = 3T+(2K_n-1)L+Nd$. Following derivation steps similar to those in~\cite{lu2016free}, it can be shown that $\widetilde{\mathbf{L}}_n$ is an operator-valued semicircular element over $\mathcal{D}$, and that $\overline{\mathbf{L}}_n$ and $\widetilde{\mathbf{L}}_n$ are free over $\mathcal{D}$. 

By setting
\begin{equation}
    \label{eq22}
    \Lambda(z)=\text{blkdiag}\{z\mathbf I_T,\mathbf 0_{2T+2K_nL+Nd}\}
\end{equation}
and substituting it into \eqref{eq18}, we obtain
\begin{equation}
    \label{eq23}
    \{(\Lambda(z)-\mathbf{L}_n)^{-1}\}_{1:T,1:T} = (z\mathbf{I}_T-\mathbf{B}_n)^{-1}
\end{equation}
Accordingly, we can further obtain
\begin{equation}
    \label{eq24}
    g_{\mathbf{B}_n}(z) = \frac{1}{T}\text{Tr}(g_{\mathbf{L}_n}^{\mathcal{D}}(\Lambda(z))_{1:T,1:T})
\end{equation}
Since $\widetilde{\mathbf{L}}_n$ is an operator-valued semicircular element over $\mathcal{D}$, and $\overline{\mathbf{L}}_n$ is free from $\widetilde{\mathbf{L}}_n$ over $\mathcal{D}$, the limiting spectral distribution of $\mathbf{L}_n$ can be characterized by the free additive convolution of the limiting spectral distributions of $\overline{\mathbf{L}}_n$ and $\widetilde{\mathbf{L}}_n$. Accordingly, the following operator-valued Cauchy transform equation can be obtained:
\begin{equation}
    \label{eq25}
    g_{\mathbf{L}_n}^{\mathcal{D}}(\Lambda(z)) = \mathbb{E}_{\mathcal{D}}[(\Lambda(z)-\mathcal{R}_{\widetilde{\mathbf{L}}_n}^{\mathcal{D}}(g_{\mathbf{L}_n}^{\mathcal{D}}(\Lambda(z)))-\overline{\mathbf{L}}_n)^{-1}],
\end{equation}
where $\mathcal{R}_{\widetilde{\mathbf{L}}_n}^{\mathcal{D}}(\mathbf{A}) = \mathbb{E}_{\mathcal{D}}(\widetilde{\mathbf{L}}_n\mathbf{A}\widetilde{\mathbf{L}}_n)$. Because $g_{\mathbf{L}_n}^{\mathcal{D}}(\Lambda(z)) \in \mathcal{D}$, we let $g_{\mathbf{L}_n}^{\mathcal{D}}(\Lambda(z)) = \text{blkdiag}\{\bm{\mathcal{B}}_n,\bm{\mathcal{C}}_n,\hat{\bm{\mathcal{C}}}_n,\hat{\bm{\mathcal{B}}}_n\}$. Meanwhile, by introducing the auxiliary variables, the right-hand side of \eqref{eq25} can be expressed as
\begin{equation}
    \label{eq26}
    \mathbb{E}_{\mathcal{D}}
    \begin{bmatrix}
            \mathbf{\Psi}_n(z) 
            & \mathbf{0} 
            & \mathbf{0} 
            & -\overline{\mathbf{G}}_{n\boldsymbol{\Theta}} \\

            \mathbf{0} 
            & \mathbf{\Phi}_n(z) 
            & -\overline{\mathbf{F}}_{n\mathbf{V}} 
            & \mathbf{I}_{(T+K_nL)} \\

            \mathbf{0} 
            & -\overline{\mathbf{F}}_{n\mathbf{V}}^{H} 
            & \hat{\mathbf{\Phi}}_n(z)
            & \mathbf{0} \\

            -\overline{\mathbf{G}}_{n\boldsymbol{\Theta}}^{H} 
            & \mathbf{I}_{(T+K_nL)} 
            & \mathbf{0} 
            & \hat{\mathbf{\Psi}}_n(z)
    \end{bmatrix}^{-1}
\end{equation}
Accordingly, the corresponding fixed-point equations can be
\begin{subequations}
    \label{eq27}
    \begin{align}
        &\bm{\Gamma}_n =(\mathbf{\Phi}_n-\overline{\mathbf{F}}_{n\mathbf{V}}\hat{\mathbf{\Phi}}_n^{-1}\overline{\mathbf{F}}_{n\mathbf{V}}^H)^{-1} \\
        &\bm{\mathcal{B}}_n=(\mathbf{\Psi}_n-\overline{\mathbf{G}}_{n\mathbf{\Theta}}(\hat{\mathbf{\Psi}}_n-\bm{\Gamma}_n)^{-1}\overline{\mathbf{G}}_{n\mathbf{\Theta}}^H)^{-1}\\
        &\hat{\bm{\mathcal{B}}}_{n,k} = \{ (\hat{\mathbf{\Psi}}_n-\overline{\mathbf{G}}_{n\mathbf{\Theta}}^H\mathbf{\Psi}_n^{-1}\overline{\mathbf{G}}_{n\mathbf{\Theta}}-\bm{\Gamma}_n)^{-1} \}_k\\
        &\bm{\Upsilon}_n =(\hat{\mathbf{\Psi}}_n-\overline{\mathbf{G}}_{n\mathbf{\Theta}}^H\mathbf{\Psi}_n^{-1}\overline{\mathbf{G}}_{n\mathbf{\Theta}})^{-1} \\
        &\hat{\bm{\mathcal{C}}}_n=(\hat{\mathbf{\Phi}}_n-\overline{\mathbf{F}}_{n\mathbf{V}}^H(\mathbf{\Phi}_n-\bm{\Upsilon}_n)^{-1}\overline{\mathbf{F}}_{n\mathbf{V}})^{-1}\\
        &\bm{\mathcal{C}}_{n,k} = \{ (\mathbf{\Phi}_n-\overline{\mathbf{F}}_{n\mathbf{V}}\hat{\mathbf{\Phi}}_n^{-1}\overline{\mathbf{F}}_{n\mathbf{V}}^H-\bm{\Upsilon}_n)^{-1} \}_k\\
        &\mathbf{\Psi}_n(z) = z\mathbf{I}_T-\sum_{r=1}^{K_n}\mathbb{E}[\widetilde{\mathbf{G}}_{\kappa(r,n),n}\mathbf{\Theta}_{\kappa(r,n)}\hat{\bm{\mathcal{B}}}_{n,r}\mathbf{\Theta}_{\kappa(r,n)}^H\notag\\
        &\widetilde{\mathbf{G}}_{\kappa(r,n),n}^H]\\
        &\mathbf{\Phi}_n(z) = -\text{blkdiag}\{ \sum_{s=1}^{S}\mathbb{E}[\widetilde{\mathbf{F}}_{0,s,n}\mathbf{v}_{n,s}\hat{\bm{\mathcal{C}}}_n\mathbf{v}_{n,s}^H\widetilde{\mathbf{F}}_{0,s,n}^H],\sum_{s=1}^{S}\mathbb{E}[\notag\\
        &\widetilde{\mathbf{F}}_{s,\kappa(1,n)}\mathbf{v}_{n,s}\hat{\bm{\mathcal{C}}}_n\mathbf{v}_{n,s}^H\widetilde{\mathbf{F}}_{s,\kappa(1,n)}^H],\cdots,\sum_{s=1}^{S}\mathbb{E}[\widetilde{\mathbf{F}}_{s,\kappa(K_n,n)}\mathbf{v}_{n,s}\notag\\
        &\hat{\bm{\mathcal{C}}}_n\mathbf{v}_{n,s}^H\widetilde{\mathbf{F}}_{s,\kappa(K_n,n)}^H]\}\\
        &\hat{\mathbf{\Phi}}_n(z) = \mathbf{I}_{Nd}-\sum_{s=1}^{S}\mathbb{E}[\mathbf{v}_{n,s}^H\widetilde{\mathbf{F}}_{0,s,n}^H\bm{\mathcal{C}}_{n,0}\widetilde{\mathbf{F}}_{0,s,n}\mathbf{v}_{n,s}]-\sum_{r=1}^{K_n}\notag\\
        &\sum_{s=1}^{S}\mathbb{E}[\mathbf{v}_{n,s}^H\widetilde{\mathbf{F}}_{s,\kappa(r,n)}^H\bm{\mathcal{C}}_{n,r}\widetilde{\mathbf{F}}_{s,\kappa(r,n)}\mathbf{v}_{n,s}]\\
        &\hat{\mathbf{\Psi}}_n(z)=-\text{blkdiag}\{\mathbf{0},\mathbb{E}[\mathbf{\Theta}_{\kappa(1,n)}^H\widetilde{\mathbf{G}}_{\kappa(1,n),n}^H\bm{\mathcal{B}}_n\widetilde{\mathbf{G}}_{\kappa(1,n),n}\mathbf{\Theta}_{\kappa(1,n)}\notag\\
        &],\cdots,\mathbb{E}[\mathbf{\Theta}_{\kappa(K_n,n)}^H\widetilde{\mathbf{G}}_{\kappa(K_n,n),n}^H\bm{\mathcal{B}}_n\widetilde{\mathbf{G}}_{\kappa(K_n,n),n}\mathbf{\Theta}_{\kappa(K_n,n)}]\}.
    \end{align}
\end{subequations}   
Here $\{\cdot\}_k$ denotes the $k$-th diagonal block of the corresponding block matrix, while 
\begin{subequations}
    \label{eq28}
    \begin{align}
        &\mathbb{E}\{\widetilde{\mathbf{F}}_{s,k}\mathbf{A}\widetilde{\mathbf{F}}_{s,k}^H\} = \frac{\epsilon^2}{R}\mathbf{W}_{s,k}\text{diag}((\mathbf{N}_{s,k}\odot\mathbf{N}_{s,k})\text{diag}(\mathbf{S}_{s,k}^H\mathbf{A}\notag\\
        &\mathbf{S}_{s,k}))\mathbf{W}_{s,k}^H\\
        &\mathbb{E}\{\widetilde{\mathbf{F}}_{s,k}^H\mathbf{A}\widetilde{\mathbf{F}}_{s,k}\} = \frac{\epsilon^2}{R}\mathbf{S}_{s,k}\text{diag}((\mathbf{N}_{s,k}\odot\mathbf{N}_{s,k})^T\text{diag}(\mathbf{W}_{s,k}^H\mathbf{A}\notag\\
        &\mathbf{W}_{s,k}))\mathbf{S}_{s,k}^H.
    \end{align}
\end{subequations}
The remaining expectation expressions follow a similar form. Therefore, by solving the fixed-point equations and applying \eqref{eq24}, the Cauchy transform of matrix $\mathbf{B}_n$ is obtained as
\begin{equation}
    \label{eq29}
    g_{\mathbf{B}_n}(z) = \frac{1}{T}\text{Tr}(\bm{\mathcal{B}}_n)
\end{equation}

Using the obtained Cauchy transform $g_{\mathbf{B}_n}$, together with \eqref{eq13}-\eqref{eq14}, the OVFP expression for the ergodic SINR of user $n$ is given by
\begin{equation}
    \label{eq30}
    \overline{\mathrm{SINR}}_n\ = \lim_{\eta \to 0}\frac{1}{2\sqrt{\eta}T}\text{Tr}[\mathbf{Y}_n(\mathbf{E}_n^H\mathbf{M}_n\mathbf{V}_n+\mathbf{V}_n^H\mathbf{M}_n\mathbf{E}_n)],
\end{equation}
where $\mathbf{Y}_n = (\hat{\mathbf{\Phi}}_n(-\sigma_n^2)-\overline{\mathbf{F}}_{n\mathbf{V}}^H(\mathbf{\Phi}_n(-\sigma_n^2)-(\hat{\mathbf{\Psi}}_n(-\sigma_n^2)-\\\overline{\mathbf{G}}_{n\mathbf{\Theta}}^H\mathbf{\Psi}_n(-\sigma_n^2)^{-1}\overline{\mathbf{G}}_{n\mathbf{\Theta}})^{-1})^{-1}\overline{\mathbf{F}}_{n\mathbf{V}})^{-1}$, $\mathbf{M}_n = -\mathbb{E}[\widetilde{\mathbf{F}}_n^H\bm{\mathcal{C}}\widetilde{\mathbf{F}}_n]\\-\overline{\mathbf{F}}_{n}^H(\mathbf{\Phi}_n(-\sigma_n^2)-(\hat{\mathbf{\Psi}}_n(-\sigma_n^2)-\overline{\mathbf{G}}_{n\mathbf{\Theta}}^H\mathbf{\Psi}_n(-\sigma_n^2)^{-1}\overline{\mathbf{G}}_{n\mathbf{\Theta}})^{-1}\\)^{-1}\overline{\mathbf{F}}_{n}$, $\mathbf{E}_n = [\mathbf{0},\mathbf{0},\cdots,\frac{1}{\sqrt{\eta}}\mathbf{e}_{n,n},\cdots,\mathbf{0}]$ and $\mathbf{e}_{n,n} \in \mathbb{C}^{SR\times d}$, $[\mathbf{e}_{n,1},\mathbf{e}_{n,2},\cdots,\mathbf{e}_{n,N}] = \mathbf{V}_n$. 
By replacing the exact ergodic SINR in \eqref{eq11} with its OVFP-based asymptotic deterministic equivalent, we obtain a deterministic surrogate of the original stochastic optimization problem. Although the resulting problem is not strictly equivalent to the original problem in finite-dimensional systems, it eliminates the need for explicit random expectation evaluation while preserving the channel uncertainty statistics through the derived fixed-point equations. The accuracy of this approximation is numerically validated in Section V, and the corresponding optimization procedure is presented in the subsequent section.

\section{Low-Complexity Joint Optimization of RIS Phase Shifts and Precoding}

Based on the OVFP expression, we develop an alternating algorithm to address the nonsmooth max–min objective, coupled RIS phases and AP precoders, and feasibility constraints. Moreau–Yosida smoothing concentrates RIS phase updates on bottleneck and near-bottleneck users, while phase parameterization ensures unit modulus. Exponential smoothing retains all user gradients for AP precoding, with projection ensuring feasibility. Progressive smoothing and warm starts balance accuracy and efficiency. Trust-region-based monotonic updates mitigate errors from fixing OVFP quantities and ensure objective-value convergence. For both subproblems, we establish approximation error bounds and approximate first-order stationarity conditions.

\subsection{RIS Phase Shift Optimization}

With $\mathbf{W}$ and the OVFP fixed-point quantities held fixed, we first consider the RIS phase optimization subproblem. The RIS phase shift vector $\bm{\theta} = [\theta_1^1,\theta_2^1,\cdots,\theta_L^1,\theta_1^2,\cdots,\theta_L^K]^T$ satisfies $e^{j\bm{\theta}} \in \mathbb{T}^{KL}$ where $\mathbb{T}^{KL}$ denotes the $KL$-dimensional torus, i.e., the Cartesian product of $KL$ unit circles constituting the unit-modulus feasible set. Since $\mathbb{T}^{KL}$ is compact and the OVFP-based SINR expression is assumed to be continuous over this set, $\overline{\mathrm{SINR}}_n$ is bounded. Furthermore, to mitigate the approximation error induced by fixing the OVFP fixed-point quantities during optimization, a trust-region constraint is introduced to restrict the variation of the RIS phase vector. By defining $f_n(\bm{\theta})=-\overline{\mathrm{SINR}}_n$, the resulting RIS phase optimization subproblem can be expressed as
\begin{subequations}
    \label{eq31}
    \begin{align}
        \min_{\bm{\theta}}&M(\mathbf{f})\\
        \text{s.t.}&||e^{j\bm{\theta}}-e^{j\bm{\theta}^{(t)}}||_F \le \bigtriangleup_{\bm{\theta}},
    \end{align}
\end{subequations}
where $\mathbf{f}=[f_1,\cdots,f_N]$ , $M(\mathbf{x})=\max_{1\le n \le N}x_n$ denotes the maximum function, $\bm{\theta}^{(t)}$ denotes the current RIS phase vector and $\bigtriangleup_{\bm{\theta}}$ is the corresponding trust-region radius. Due to the nonsmoothness of the maximum function, the resulting problem cannot be directly addressed using conventional gradient-based methods. To overcome this difficulty, we employ the Moreau–Yosida approximation to obtain a smooth surrogate. Specifically, the approximate function is defined as~\cite{yosida2012functional}
\begin{equation}
    \label{eq32}
    M_{\mu}(\mathbf{x}) = \min_{\mathbf{z}}\{M(\mathbf{z})+\mu||\mathbf{z}-\mathbf{x}||_2^2\},
\end{equation}
where $\mu$ is the regularization parameter. For the maximum function, its Moreau–Yosida approximation admits the following closed-form expression~\cite{zhang2008compensated,yin2022tight}
\begin{equation}
    \label{eq33}
    M_{\mu}(\mathbf{x}) = \mu||\mathbf{x}||_2^2-\frac{1}{4\mu}||2\mu\mathbf{x}-P_{\bigtriangleup}(2\mu\mathbf{x})||_2^2,
\end{equation}
where $\bigtriangleup=\{\mathbf{x}\in \mathbb{R}_{+}^N:\sum_n x_n = 1\}$ is the unit simplex, and $P_{\bigtriangleup}$ denotes the Euclidean projection onto $\bigtriangleup$. Accordingly, a smooth surrogate of the nonsmooth problem \eqref{eq31} can be constructed:
\begin{subequations}
    \label{eq34}
    \begin{align}
        \min_{\bm{\theta}}&M_\mu(\mathbf{f})\\
        \text{s.t.}&||e^{j\bm{\theta}}-e^{j\bm{\theta}^{(t)}}||_F \le \bigtriangleup_{\bm{\theta}},
    \end{align}
\end{subequations}
 The following theorem characterizes the approximation error between the smooth surrogate problem \eqref{eq34} and the original nonsmooth problem \eqref{eq31}.
\begin{Theorem}
    Suppose the minimizer of problem \eqref{eq31} is $\bm{\theta}^*$, then the minimizer  $\hat{\bm{\theta}}$ of \eqref{eq34} satisfies
    \begin{equation}
        \label{eq35}
        -\frac{1}{4\mu} \le M(\mathbf{f}(\bm{\theta}^*))-M(\mathbf{f}(\hat{\bm{\theta}})) \le 0
    \end{equation}
\end{Theorem}
\begin{proof}
    It can be proved that~\cite{zhang2008compensated,yin2022tight}
    \begin{equation}
        \label{eq36}
        -\frac{1}{4\mu} \le M_\mu(\mathbf{f}(\bm{\theta}))-M(\mathbf{f}(\bm{\theta})) \le 0.
    \end{equation}
    Therefore, we have 
    \begin{subequations}
        \label{eq37}
        \begin{align}
            &-\frac{1}{4\mu} \le M_\mu(\mathbf{f}(\bm{\theta}^*))-M(\mathbf{f}(\bm{\theta}^*)) \le 0\\
            &-\frac{1}{4\mu} \le M_\mu(\mathbf{f}(\hat{\bm{\theta}}))-M(\mathbf{f}(\hat{\bm{\theta}})) \le 0.
        \end{align}
    \end{subequations}
    By the optimality condition, we have
    \begin{subequations}
        \label{eq38}
        \begin{align}
            &M_\mu(\mathbf{f}(\hat{\bm{\theta}})) \leq M_\mu(\mathbf{f}(\bm{\theta}^*))\\
            &M(\mathbf{f}(\bm{\theta}^*)) \leq M(\mathbf{f}(\hat{\bm{\theta}})).
        \end{align}
    \end{subequations}
    Adding these inequalities together we obtain \eqref{eq35}. 
\end{proof}
The smooth RIS phase surrogate can be solved by Nesterov’s accelerated projected gradient method. By the chain rule,
\begin{equation}
    \label{eq39}
    \bigtriangledown_{\bm{\theta}}M_\mu(\mathbf{f}) = \bigtriangledown_{\bm{\theta}}\mathbf{f}\cdot P_{\bigtriangleup}(2\mu\mathbf{f}),
\end{equation}
where $\bigtriangledown_{\bm{\theta}}\mathbf{f}=[\bigtriangledown_{\bm{\theta}}f_1,\cdots,\bigtriangledown_{\bm{\theta}}f_N]$ and
\begin{subequations}
    \label{eq40}
    \begin{align}
        &\bigtriangledown_{\bm{\theta}}f_n = \iota(\frac{1}{2\sqrt{\eta}T}[\text{Im}\{\text{diag}(\bm{\mathcal{U}}_n\bm{\mathcal{Z}}_n-\bm{\mathcal{Z}}_n\bm{\mathcal{U}}_n)\}]_{1+T:T+K_nL})\\
        &\bm{\mathcal{U}}_n = \overline{\mathbf{G}}_{n\mathbf{\Theta}}^H\mathbf{\Psi}_n^{-1}\overline{\mathbf{G}}_{n\mathbf{\Theta}}\\
        &\bm{\mathcal{Z}}_n = \bm{\mathcal{L}}_n\bm{\mathcal{K}}_n\overline{\mathbf{F}}_n\bm{\mathcal{H}}_n\overline{\mathbf{F}}_n^H\bm{\mathcal{K}}_n\bm{\mathcal{L}}_n\\
        &\bm{\mathcal{H}}_n = \mathbf{V}_n\bm{Y}_n\mathbf{E}_n^H + \mathbf{E}_n\bm{Y}_n\mathbf{V}_n^H - \mathbf{V}_n\bm{Y}_n\bm{\mathcal{R}}_n\bm{Y}_n\mathbf{V}_n^H\\
        &\bm{\mathcal{R}}_n = \mathbf{E}_n^H\mathbf{M}_n\mathbf{V}_n + \mathbf{V}_n^H\mathbf{M}_n\mathbf{E}_n\\
        &\bm{\mathcal{L}}_n = (\hat{\mathbf{\Psi}}_n-\overline{\mathbf{G}}_{n\mathbf{\Theta}}^H\mathbf{\Psi}_n^{-1}\overline{\mathbf{G}}_{n\mathbf{\Theta}})^{-1}\\
        &\bm{\mathcal{K}}_n = (\mathbf{\Phi}_n-(\hat{\mathbf{\Psi}}_n-\overline{\mathbf{G}}_{n\mathbf{\Theta}}^H\mathbf{\Psi}_n^{-1}\overline{\mathbf{G}}_{n\mathbf{\Theta}})^{-1})^{-1},
    \end{align}
\end{subequations}
where $\iota(\cdot)$ denotes a zero-padding mapping that extends a $K_nL$-dimensional vector to a $KL$-dimensional vector by inserting zeros at the positions corresponding to the indices of RISs that do not serve user $n$. Moreover, $P_{\bigtriangleup}(2\mu\mathbf{f})=[p_1,\cdots,p_N]^T$. In particular, when $M(\mathbf{f})-f_n > \frac{1}{2\mu}$, the corresponding projection coefficient satisfies $p_n = 0$~\cite{zhang2008compensated,yin2022tight}. Furthermore, we establish that a first-order stationary point of problem \eqref{eq34} approximately satisfies the first-order stationarity conditions of problem \eqref{eq31}.
\begin{Theorem}
    Let $\mathcal{C}_{\bm{\theta}}$ denote the feasible set defined by the trust-region constraint, and suppose that $\hat{\bm{\theta}}$ is a first-order stationary point of problem \eqref{eq34}. For any prescribed $\varepsilon>0$, if $\mu > \frac{1}{2\varepsilon}$, then there exists a nonnegative weight vector $\hat{\mathbf{p}}=[\hat{p}_1,\cdots,\hat{p}_N]$, with $\sum_{n=1}^{N}\hat{p}_n=1$, satisfying
    \begin{subequations}
        \label{eq41}
        \begin{align}
            &\mathbf{0} \in \sum_{n=1}^{N}\hat{p}_n\bigtriangledown_{\bm{\theta}}f_n(\hat{\bm{\theta}})+\mathcal N_{\mathcal{C}_{\bm{\theta}}}(\hat{\bm{\theta}}),\\
            &M(\mathbf{f}(\hat{\bm{\theta}})) - f_n(\hat{\bm{\theta}}) < \varepsilon, \ \forall n:\hat{p}_n>0,
        \end{align}
    \end{subequations}
    where $\mathcal N_{\mathcal C_\theta}(\widehat{\boldsymbol\theta})$ denotes the normal cone to the feasible set $\mathcal C_\theta$ at $\widehat{\boldsymbol\theta}$.
\end{Theorem}
\begin{proof}
    Since $\hat{\bm{\theta}}$ is a first-order stationary point of the constrained smooth surrogate problem, there necessarily exists a nonnegative and nonzero vector $\hat{\mathbf{p}}$ such that (41a) holds. Moreover, because $M(\mathbf{f})-f_n > \frac{1}{2\mu}$ implies $p_n = 0$, it follows that $M(\mathbf{f}(\hat{\bm{\theta}}))-f_n(\hat{\bm{\theta}}) \le \frac{1}{2\mu} < \varepsilon$ for any $\hat{p}_n > 0$. This completes the proof.
\end{proof}
For the original nonsmooth problem subject to the same feasible set, the first-order stationarity condition requires the existence of a convex combination of the gradients of the active functions whose negative belongs to the normal cone of the feasible set. Accordingly, a solution satisfying \eqref{eq41} is referred to as an $\varepsilon$-approximate first-order stationary point of the corresponding constrained nonsmooth problem. Building upon the above theoretical results, we propose an efficient method for solving problem \eqref{eq31}. Specifically, the regularization parameter $\mu$ is progressively increased at each iteration, while the solution obtained from the preceding iteration is employed as a warm start, thereby yielding an effective solution to problem \eqref{eq31}. The resulting solution is then substituted into the fixed-point equations \eqref{eq27} to reevaluate the OVFP-based minimum user ergodic SINR. If this SINR increases, the candidate solution is accepted and problem \eqref{eq31} is updated accordingly; otherwise, the current solution is retained and the trust-region radius is reduced. This procedure is repeated until convergence. The detailed steps are summarized in Algorithm \ref{alg1}.
\begin{algorithm}
\caption{Moreau-Yosida-Regularized Deterministic-Equivalent Optimization Algorithm} 
\label{alg1} 
\begin{algorithmic}[1] 
\REQUIRE Channel-related matrices $\mathbf{F}_{n\mathbf{V}}$, $\mathbf{G}_n$, trust-region radius $\bigtriangleup_{\bm{\theta}}$, tolerance $\epsilon_{tol}$. 
\ENSURE Optimized RIS phase vector  $\bm{\theta}^*$ 
\STATE Initialize using the current RIS phase vector $\bm{\theta}^{(0)}$ and $t = 0$ 
\REPEAT
\STATE Compute the OVFP expression $f_n(\bm{\theta}^{(t)})$ using \eqref{eq27}-\eqref{eq30}.
\STATE Initialize $\mu = 10^{-3}$, gap = 1
\REPEAT
\STATE Solve problem \eqref{eq34} for $\bm{\theta}$ with current $\mu$
\STATE Calculate $P_{\bigtriangleup}(2\mu\mathbf{f})=[p_1,\cdots,p_N]^T$
\STATE gap $\gets \max_{n\in I}f_n(\bm{\theta}) - \min_{n\in I}f_n(\bm{\theta})$, $I=\{n:p_n>0\}$
\IF{gap > 0}
\STATE $\mu \gets \max\{\frac{1}{2\text{gap}},2\mu\}$
\ENDIF
\UNTIL {gap < $\epsilon_{tol}$}
\STATE Compute $M(\mathbf{f}(\bm{\theta}))$ using \eqref{eq27}-\eqref{eq30}
\IF{$M(\mathbf{f}(\bm{\theta}))<M(\mathbf{f}(\bm{\theta}^{(t)}))$}
\STATE $\bm{\theta}^{(t+1)} = \bm{\theta}$
\STATE $t = t+1$
\ELSE
\STATE $\bigtriangleup_{\bm{\theta}} \gets \max(\bigtriangleup_{\bm{\theta}}^{min},\bigtriangleup_{\bm{\theta}}/2)$
\ENDIF
\UNTIL {$M(\mathbf{f}(\bm{\theta}^{(t)}))$ converges or $\bigtriangleup_{\bm{\theta}} = \bigtriangleup_{\bm{\theta}}^{min}$}
\RETURN $\bm{\theta}^*$.
\end{algorithmic} 
\end{algorithm}

\subsection{AP Precoding Optimization}

Following the RIS phase optimization, we now address the AP precoding subproblem. Unlike the RIS phase optimization, the optimization of the precoding matrix $\mathbf{W}$ must explicitly account for the AP transmit-power constraints.

Both the Moreau–Yosida and exponential smoothing approximations can address the nonsmooth max-min objective, but they exhibit different gradient-weighting mechanisms. For RIS phase optimization, the Moreau–Yosida approximation smooths the objective function in the space of user SINR values rather than directly regularizing the phase variables. Specifically, its gradient is expressed as a weighted combination of individual user gradients, where the weights are determined by projection onto the probability simplex. This projection allows users sufficiently far from the current bottleneck to receive zero weights, thereby concentrating the phase optimization on users that dominate the fairness objective. In contrast, exponential smoothing assigns strictly positive weights to all users while emphasizing those with lower SINRs. For AP precoding optimization, this weighting mechanism retains gradient contributions from all users, facilitating the joint adjustment of beamforming directions and power allocation. Combined with projected gradient updates, the exponential smoothing approach enables efficient precoding optimization under the transmit-power constraints. Therefore, we adopt the Moreau–Yosida approximation for RIS phase optimization and exponential smoothing for AP precoding optimization. With $\bm{\Theta}$ and the OVFP fixed-point quantities held fixed, we define $g_n(\mathbf{W}) = \overline{\mathrm{SINR}}_n$, the AP precoding subproblem is then expressed as
\begin{subequations}
    \label{eq42}
    \begin{align}
        \max_{\mathbf{W}} \ &m(\mathbf{g})\\
        \text{s.t.}&\text{Tr}(\mathbf{W}\mathbf{W}^H)\le P,\\
        &||\mathbf{W}-\mathbf{W}^{(t)}||_F \le \bigtriangleup_{\mathbf{W}},
    \end{align}
\end{subequations}
where $\mathbf{g} = [g_1,\cdots,g_N]$, $m(\mathbf{g}) = \min_{1\le n \le N}g_n$ denotes the minimum function, $\mathbf{W}^{(t)}$ denotes the current precoding matrix and $\bigtriangleup_{\mathbf{W}}$ is the corresponding trust-region radius. By introducing the exponential smoothing approximation, the minimum function $m(\mathbf{g})$ can be approximated by the following smooth function
\begin{equation}
    \label{eq43}
    m_{\beta}(\mathbf{g}) = -\frac{1}{\beta}\log(\sum_{n=1}^{N}\exp(-\beta g_n)),
\end{equation}
where $\beta$ denotes the smoothing parameter. As $\beta$ increases, $m_{\beta}(\mathbf{g})$ progressively approaches the original minimum function $m(\mathbf{g})$. Accordingly, we construct the following smooth surrogate of the nonsmooth subproblem \eqref{eq42}:
\begin{subequations}
    \label{eq44}
    \begin{align}
        \max_{\mathbf{W}} \ &m_{\beta}(\mathbf{g})\\
        \text{s.t.}&\text{Tr}(\mathbf{W}\mathbf{W}^H)\le P,\\
        &||\mathbf{W}-\mathbf{W}^{(t)}||_F \le \bigtriangleup_{\mathbf{W}},
    \end{align}
\end{subequations}
Similarly, the following theorem characterizes the approximation error between the smooth surrogate problem \eqref{eq44} and the original nonsmooth problem \eqref{eq42}.
\begin{Theorem}
    Suppose that $\mathbf{W}^*$ and $\hat{\mathbf{W}}$ are global maximizers of problems \eqref{eq42} and \eqref{eq44}, respectively. Then
    \begin{equation}
        \label{eq45}
        0 \le m(\mathbf{g}(\mathbf{W}^*)) - m(\mathbf{g}(\hat{\mathbf{W}})) \le \frac{\log N}{\beta}
    \end{equation}
\end{Theorem}
\begin{proof}
    Since $m(\mathbf{g}) \le g_n$ holds for every $n$, it follows that 
    \begin{equation}
        \label{eq46}
        \exp(-\beta m(\mathbf{g})) \le \sum_{n=1}^{N}\exp(-\beta g_n) \le N\exp(-\beta m(\mathbf{g})),
    \end{equation}
    and hence
    \begin{equation}
        \label{eq47}
        0 \le m(\mathbf{g}) - m_{\beta}(\mathbf{g}) \le \frac{\log N}{\beta}.
    \end{equation}
    Combining \eqref{eq47} with the optimality conditions yields $m(\mathbf{g}(\hat{\mathbf{W}})) \ge m_{\beta}(\mathbf{g}(\hat{\mathbf{W}})) \ge m_{\beta}(\mathbf{g}(\mathbf{W}^*)) \ge m(\mathbf{g}(\mathbf{W}^*)) - \frac{\log N}{\beta}$ and $m(\mathbf{g}(\hat{\mathbf{W}})) \le m(\mathbf{g}(\mathbf{W}^*))$, thereby establishing \eqref{eq45}. This completes the proof.
\end{proof}
Problem \eqref{eq44} is solved by Nesterov’s accelerated gradient method, projecting each iterate onto the transmit-power, user-centric sparsity, and trust-region feasible set. Its gradient is
\begin{equation}
    \label{eq48}
    \bigtriangledown_{\mathbf{W}}m_{\beta}(\mathbf{g}) = \sum_{n=1}^{N}\alpha_n\bigtriangledown_{\mathbf{W}}g_n(\mathbf{W}),
\end{equation}
where 
\begin{subequations}
    \label{eq49}
    \begin{align}
        &\alpha_n = \frac{\exp(-\beta g_n(\mathbf{W}))}{\sum_{j=1}^{N}\exp(-\beta g_j(\mathbf{W}))}\\
        &\bigtriangledown_{\mathbf{W}}g_n(\mathbf{W}) = \frac{1}{2\sqrt{\eta}T}(\mathbf{M}_n\mathbf{V}_n\mathbf{Y}_n\mathbf{C}_n + \mathbf{M}_n\mathbf{E}_n\mathbf{Y}_n\mathbf{D}_n - \notag\\
        &\mathbf{M}_n\mathbf{V}_n\mathbf{Q}_n\mathbf{D}_n)\odot((\text{diag}(\mathbf{\mathcal{A}}_{1:S,n})\mathbf{\mathcal{A}})\otimes\mathbf{1}_{R\times d})\\
        &\mathbf{D}_n = \text{diag}(\mathbf{q}_n)\otimes\mathbf{I}_{d}\\
        &\mathbf{C}_n = (\mathbf{D}_n - \mathbf{I}_{Nd})/(\sqrt{\eta}-1)\\
        &\mathbf{Q}_n = \mathbf{Y}_n(\mathbf{E}_n^H\mathbf{M}_n\mathbf{V}_n+\mathbf{V}_n^H\mathbf{M}_n\mathbf{E}_n)\mathbf{Y}_n.
    \end{align}
\end{subequations}
Furthermore, the corresponding approximate first-order stationarity conditions are established, based on which an ($\epsilon,\tau$)-approximate first-order stationary point is defined.
\begin{Theorem}
    Let $\mathcal{C}_{\mathbf{W}}$ denote the feasible set defined by the AP transmit-power, user-centric sparsity, and trust-region constraints, and suppose that $\widehat{\mathbf{W}}$ is a first-order stationary point of problem \eqref{eq44}. For any prescribed $\varepsilon>0$ and weight threshold $\tau\in(0,1/N)$, if $\beta>\frac{1}{\varepsilon}\log\frac{1}{\tau}$, then there exists a nonnegative weight vector $\boldsymbol{\alpha}=[\alpha_1,\ldots,\alpha_N]^T$, with $\sum_{n=1}^{N}\alpha_n=1$, satisfying
    \begin{subequations}
        \label{eq50}
        \begin{align}
            \mathbf{0}\in &-\sum_{n=1}^{N}\alpha_n\nabla_{\mathbf{W}}g_n(\widehat{\mathbf{W}})+\mathcal N_{\mathcal{C}_{\mathbf{W}}}(\widehat{\mathbf{W}}),\\
            g_n(\widehat{\mathbf{W}})&-m(\mathbf{g}(\widehat{\mathbf{W}}))<\varepsilon,\quad\forall n:\alpha_n>\tau,
        \end{align}
    \end{subequations}
    where $\mathcal N_{\mathcal{C}_{\mathbf{W}}}(\widehat{\mathbf{W}})$ denotes the normal cone to the feasible set $\mathcal{C}_{\mathbf{W}}$ at $\widehat{\mathbf{W}}$.
\end{Theorem}
\begin{proof}
    Since $\hat{\mathbf{W}}$ is a first-order stationary point of problem (44), (50a) holds. From (49a), we can obtain $\alpha_n \leq \frac{\text{exp}(-\beta g_n)}{\text{exp}(-\beta m(\mathbf{g}))} = \exp[-\beta(g_n-m(\mathbf{g}))]$, then $g_n - m(\mathbf{g}) \le \frac{1}{\beta}\log \frac{1}{\alpha_n}$. For any $\alpha_n > \tau$, we have $g_n - m(\mathbf{g}) < \frac{1}{\beta}\log\frac{1}{\tau} < \epsilon$, where the last inequality follows from the prescribed condition on $\beta$. Thus, (50b) holds.
\end{proof}
Algorithm \ref{alg2} summarizes the AP precoding procedure.
\begin{algorithm}
\caption{Exponential-Smoothing-Based Deterministic-Equivalent Optimization Algorithm} 
\label{alg2} 
\begin{algorithmic}[1] 
\REQUIRE Channel-related matrices $\mathbf{F}_{n}$, $\mathbf{G}_{n\Theta}$, trust-region radius $\bigtriangleup_{\mathbf{W}}$, tolerance $\epsilon_{tol}$. 
\ENSURE Optimized AP precoding matrix  $\bm{W}^*$ 
\STATE Initialize using the current precoding matrix $\bm{W}^{(0)}$, $t=0$
\REPEAT
\STATE Compute the OVFP expression $g_n(\bm{W}^{(t)})$ using \eqref{eq27}-\eqref{eq30}.
\STATE Initialize $\beta_0 = 10^{-3}$, $i = 0$
\REPEAT
\STATE Solve problem \eqref{eq44} for $\bm{W}$ with current $\beta_i$
\STATE $\beta_{i+1} \gets \min\{\beta_{max},2\beta_i\}$
\STATE $i = i+1$
\UNTIL {$|m_{\beta_{i}}(\mathbf{g})-m_{\beta_{i-1}}(\mathbf{g})|<\epsilon_{tol}$ or $\beta_i=\beta_{max}$}
\STATE Compute $m(\mathbf{g}(\mathbf{W}))$ using \eqref{eq27}-\eqref{eq30}.
\IF{$m(\mathbf{g}(\mathbf{W})) > m(\mathbf{g}(\mathbf{W}^{(t)}))$}
\STATE $\mathbf{W}^{(t+1)} = \mathbf{W}$
\STATE $t = t+1$
\ELSE
\STATE $\bigtriangleup_{\mathbf{W}} \gets \max(\bigtriangleup_{\mathbf{W}}^{min},\bigtriangleup_{\mathbf{W}}/2)$
\ENDIF
\UNTIL {$m(\mathbf{g}(\mathbf{W}^{(t)}))$ converges or $\bigtriangleup_{\mathbf{W}} = \bigtriangleup_{\mathbf{W}}^{min}$}
\RETURN $\bm{W}^*$.
\end{algorithmic} 
\end{algorithm}
Within an alternating optimization framework, the RIS phases and precoding matrix are updated sequentially until convergence. The complete solution procedure is presented in Algorithm \ref{alg3}.
\begin{algorithm}
\caption{OVFP-Based Alternating Optimization Algorithm} 
\label{alg3} 
\begin{algorithmic}[1] 
\REQUIRE Channel-related matrices $\mathbf{F}_{n}$, $\mathbf{G}_{n}$. 
\ENSURE Optimized precoding matrix and RIS phase vector  $(\bm{W}^*,\bm{\theta}^*)$
\STATE Randomly initialize $\bm{W}$, $\bm{\theta}$
\REPEAT
\STATE Solve $\bm{\theta}$ using Algorithm \ref{alg1}.
\STATE Solve $\bm{W}$ using Algorithm \ref{alg2}.
\UNTIL {The minimum OVFP-based user SINR converges.}
\RETURN $\bm{W}^*$, $\bm{\theta}^*$.
\end{algorithmic} 
\end{algorithm}

\subsection{Convergence and Computational Complexity Analysis}

\subsubsection{Convergence Analysis}
According to \eqref{eq36} and \eqref{eq47}, the two smoothed objective functions uniformly converge to their nonsmooth counterparts as the smoothing parameters $\mu$ and $\beta$ increase. Moreover, by the properties of the simplex projection, the gap defined in Algorithm 1 satisfies $0\leq\mathrm{gap}_i\leq\frac{1}{2\mu_i}\leq\frac{1}{2^{i+1}\mu_0}$. Therefore, the Moreau–Yosida smoothing procedure terminates within a finite number of parameter updates for any prescribed positive tolerance. Similarly, the smoothing procedure in Algorithm 2 terminates within a finite number of parameter updates due to the prescribed upper bound $\beta_{\max}$. Let $J(\boldsymbol\theta,\mathbf W)=\min_n\overline{\mathrm{SINR}}_n(\boldsymbol\theta,\mathbf W)$ denote the OVFP-based objective function. According to the trust-region acceptance criteria in Algorithms 1 and 2, we have
\begin{equation}
    \label{eq51}
    \begin{aligned}
    J(\boldsymbol\theta^{(t)},\mathbf W^{(t)})&\leq J(\boldsymbol\theta^{(t+1)},\mathbf W^{(t)})\\
    &\leq J(\boldsymbol\theta^{(t+1)},\mathbf W^{(t+1)}).
    \end{aligned}
\end{equation}
Furthermore, owing to the compactness of the joint feasible set, provided that the OVFP expression is continuous and the fixed-point equations are accurately solved, the generated objective sequence is monotonically nondecreasing and bounded above, thereby ensuring the objective-value convergence of Algorithm 3.

\subsubsection{Computational Complexity Analysis}
The computational complexity of the proposed algorithm is primarily dominated by OVFP fixed-point evaluation and gradient computation. For notational convenience, define $\mathcal{X}=3T+2KL+Nd$, $\mathcal{Y}=\max\{T,L,R,Nd\}$, $\mathcal{Z}=\max\{T+KL,Nd,SR\}$. By accounting for the matrix inversions, matrix multiplications, and second-order statistical mappings in (27), the computational complexity of evaluating the OVFP-based objective is bounded by $C_{\mathrm{OVFP}}=\mathcal O(NI_{\mathrm{fp}}[\mathcal{X}^3+S(K+1)\mathcal{Y}^3]+N\mathcal{Z}^3)$, where $I_{\mathrm{fp}}$ denotes the number of fixed-point iterations. According to \eqref{eq39}–\eqref{eq40} and \eqref{eq48}–\eqref{eq49}, neglecting the computational overhead of constraint projections, the complexity of a single gradient iteration for either subproblem is bounded by $\mathcal O(N\mathcal{Z}^3)$. Consequently, the overall computational complexity of Algorithm 3 is given by
\begin{equation}
    \label{eq52}
    \mathcal O\Big(I_{\mathrm{A}}\big[(I_\theta+I_W)C_{\mathrm{OVFP}}+N\mathcal{Z}^3(I_\theta I_\mu J_\theta+I_WI_\beta J_W)\big]\Big),
\end{equation}
where $I_{\mathrm{A}}$ denotes the number of alternating optimization iterations, $I_\theta$ and $I_W$ denote the numbers of trust-region trials, $I_\mu$ and $I_\beta$ denote the numbers of smoothing stages, and $J_\theta$ and $J_W$ denote the numbers of gradient iterations per smoothing stage. 

\section{Numerical Simulation And Analysis}

In this section, we first validate the OVFP-based ergodic SINR and compare OVFP- and Monte Carlo-based optimization in accuracy, minimum SINR, and computational time. We then evaluate the proposed algorithm against benchmarks under different channel perturbations, SNRs, and system scales, including varying numbers of RISs, APs, and users.

In the simulation setup, the deterministic component of the downlink channel obtained from uplink channel estimation is generated according to the Rician fading model, expressed as $\mathbf{H}_{est} = \sqrt{\frac{K_R}{K_R+1}}\mathbf{H}_{Los} + \sqrt{\frac{1}{K_R+1}}\mathbf{Z}$, where $K_R$ denotes the Rician factor ($K_R = 3 \ dB$) and $\mathbf{Z} \sim \mathcal{CN}(\mathbf{0},\mathbf{\sigma_0}^2)$. Each RIS is equipped with $L=16$ reflecting elements, and the noise power is fixed at $\sigma_n^2=1$. The total transmit power at the AP side is determined by the prescribed SNR and noise power. Furthermore, unless otherwise specified, we set $S=R=N=T=5$ throughout the simulations. To comprehensively evaluate the performance of the proposed algorithm, we consider Goal-Attainment-Based Sequential Quadratic Programming (GA-SQP)~\cite{11039062,10909184}, the Interior-Point Method (IPM)~\cite{10869290}, and an alternating optimization algorithm combining Regularized Zero-Forcing (RZF) precoding with SQP, denoted as SQP-RZF, as benchmark methods. Furthermore, considering the stochastic nature of problem \eqref{eq11}, we include a sample-based optimization algorithm combining stochastic gradient descent (SGD) and majorization–minimization (MM), denoted as SGD-MM.

\subsection{Accuracy and Computational Efficiency of the OVFP SINR Expression}
\subsubsection{Accuracy Analysis of the OVFP Expression}
\begin{figure}[htbp]
  \centering
  \subfigure[]{
  \label{F2a}
  \includegraphics[width=0.48\columnwidth]{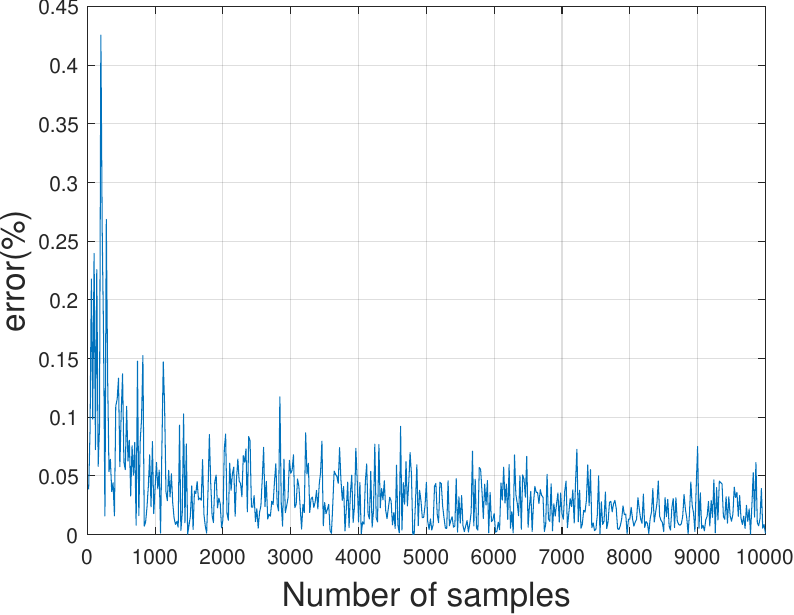}}
  \subfigure[]{
  \label{F2b}
  \includegraphics[width=0.48\columnwidth]{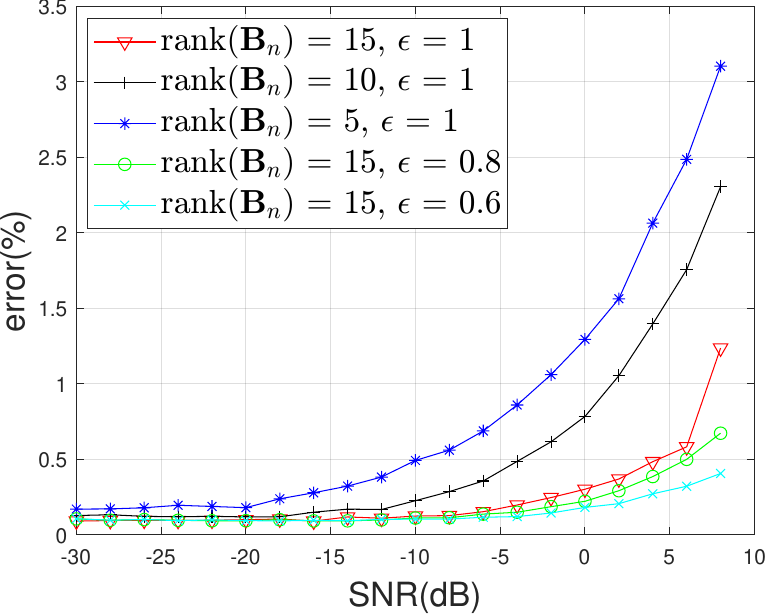}}
  \caption{Relative approximation errors: (a) Monte Carlo estimation error; (b) OVFP approximation error.}
\end{figure}

To evaluate the accuracy of the derived OVFP expression for the ergodic SINR, we compare its results with Monte Carlo simulations. Fig.~\ref{F2a} shows that the relative Monte Carlo estimation error is below $0.5\%$ with a few dozen samples and $0.05\%$ with $10^4$ samples; the latter results serve as the benchmark for assessing OVFP accuracy. In Fig.~\ref{F2b} under identical channel statistics, the approximation error generally decreases with effective matrix rank, especially at high SNRs, but increases with SNR. It also generally increases with perturbation strength $\epsilon$. This behavior can be attributed to finite-dimensional spectral fluctuations, which become more influential as noise regularization weakens at high SNRs. Larger effective matrix dimensions generally improve the accuracy of OVFP approximations, whereas at high SNRs, the weakened regularization effect of noise on the interference covariance matrix makes matrix inversion more sensitive to small eigenvalues and their approximation errors. Overall, the derived OVFP expression closely matches the Monte Carlo results, particularly at larger effective matrix ranks and low-to-moderate SNRs, validating the effectiveness of the proposed deterministic equivalent analysis based on operator-valued free probability theory. Based on the above results, the SNR is set to $-20$ dB in the following simulations unless otherwise specified.

\subsubsection{Computational Efficiency of the OVFP SINR Expression}

\begin{figure}[htbp]
  \centering
  \subfigure[]{
  \label{F3a}
  \includegraphics[width=0.48\columnwidth]{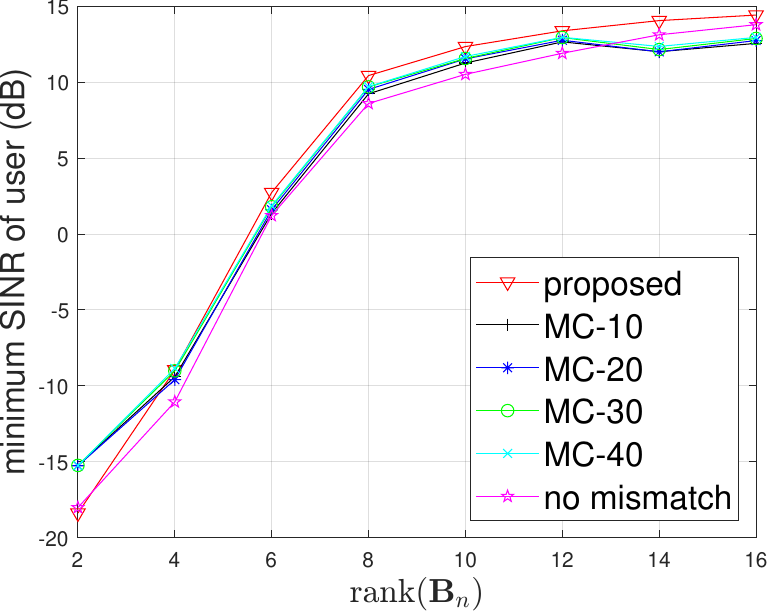}}
  \subfigure[]{
  \label{F3b}
  \includegraphics[width=0.48\columnwidth]{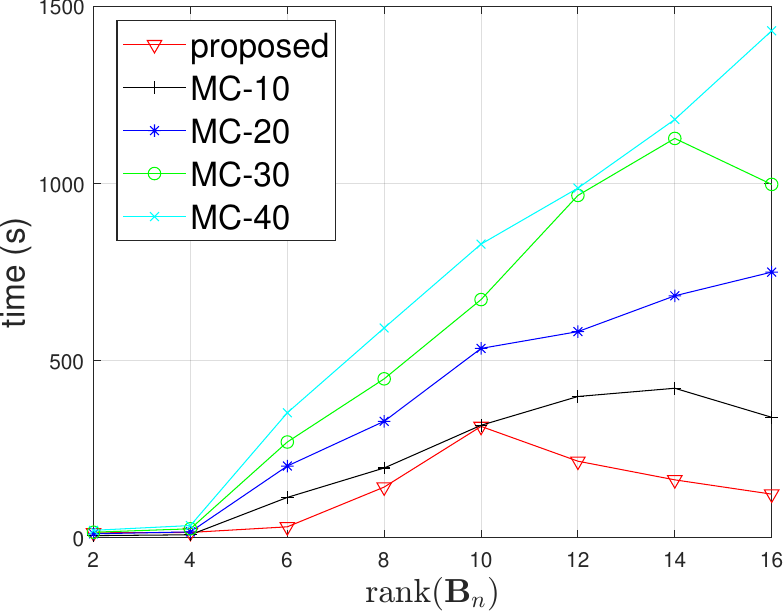}}
  \caption{Comparison between OVFP and Monte Carlo methods: (a) minimum SINR of users; (b) computational time.}
  \label{F3}
\end{figure}

Fig.~\ref{F3} compares the minimum user SINR and computational time of the proposed algorithm employing the OVFP expression and Monte Carlo estimation with different sample sizes. As shown in Fig.~\ref{F3a}, OVFP-based optimization exhibits more evident SINR advantages at larger matrix ranks. At a matrix rank of $16$, it achieves a minimum user SINR of approximately $14.5$ dB, outperforming MC-40 and the method neglecting channel mismatch by approximately $1.5$ dB and $0.7$ dB, respectively. These gains highlight the benefits of avoiding finite-sample estimation errors and explicitly characterizing channel uncertainty. Fig.~\ref{F3b} shows that the computational time of Monte Carlo-based optimization generally increases with the number of channel samples, owing to the repeated evaluation of sample-based SINRs and their gradients. In contrast, OVFP-based optimization replaces explicit sample-based expectation evaluations with deterministic fixed-point computations, thereby substantially reducing the computational overhead, particularly when a large number of channel samples is required. Overall, OVFP-based optimization achieves superior SINR performance with lower computational overhead under the considered sampling budgets, demonstrating its advantages for stochastic transmission optimization.

\subsection{Algorithm Performance Comparison Under Different Channel Conditions}

\subsubsection{Impact of Channel Perturbation Strength}
\begin{figure}[htbp]
  \centering
  \subfigure[]{
  \label{F4a}
  \includegraphics[width=0.48\columnwidth]{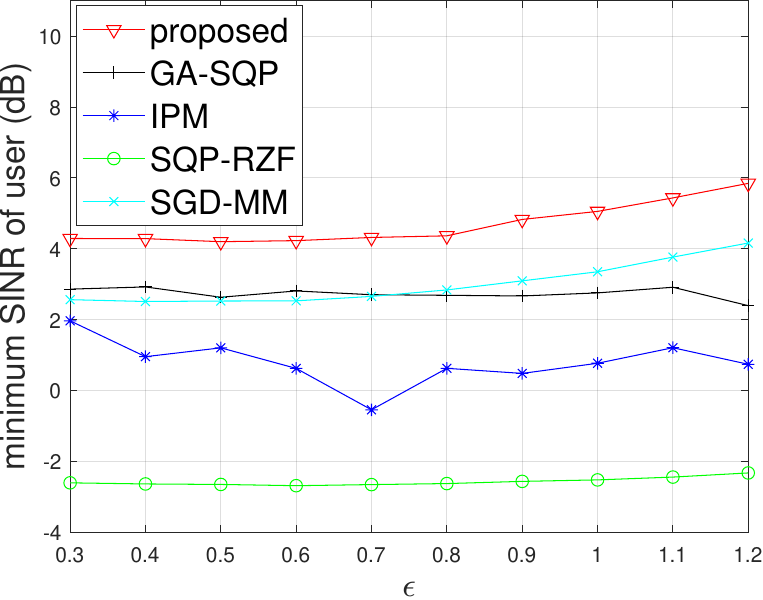}}
  \subfigure[]{
  \label{F4b}
  \includegraphics[width=0.48\columnwidth]{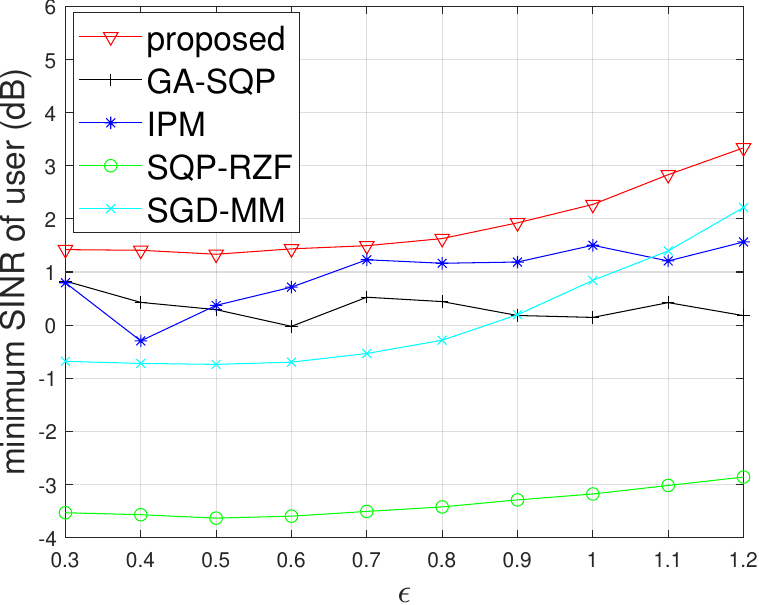}}
  \caption{Impact of channel perturbation strength: (a) $K = 6$, $R = 10$, $T = 10$; (b) $K = 4$, $R = 5$, $T = 5$.}
  \label{F4}
\end{figure}

Fig.~\ref{F4} compares the minimum user SINR achieved by different algorithms under varying channel perturbation strengths for two system scales. In the larger system, at a perturbation strength of $1.2$, the proposed algorithm achieves a minimum user SINR of approximately $5.9$ dB, outperforming GA-SQP, IPM, SQP-RZF and SGD-MM by $3.4$ dB, $5.1$ dB, $8.2$ dB and $1.8$ dB respectively. For the smaller system, it maintains a clear advantage, achieving approximately $3.4$ dB, which is $1$ dB higher than the closest competitor, SGD-MM. Compared with the benchmark algorithms, the proposed algorithm exhibits smoother performance curves, with the minimum user SINR generally increasing as the channel perturbation strength increases. GA-SQP and IPM exhibit limited performance improvements and even degradation over certain perturbation ranges, while SQP-RZF is restricted by its precoding structure, and SGD-MM is limited by the accuracy of stochastic gradient estimation under finite sampling. In contrast, the proposed algorithm employs tailored smoothing strategies for the RIS phase and AP precoding subproblems, thereby enabling more effective optimization of the nonsmooth fairness objective. Overall, the proposed algorithm demonstrates superior SINR performance and greater stability across different channel perturbation strengths and system scales.

\subsubsection{SINR Performance under Different System Configurations}
\begin{figure}[htbp]
  \centering
  \subfigure[]{
  \label{F5a}
  \includegraphics[width=0.48\columnwidth]{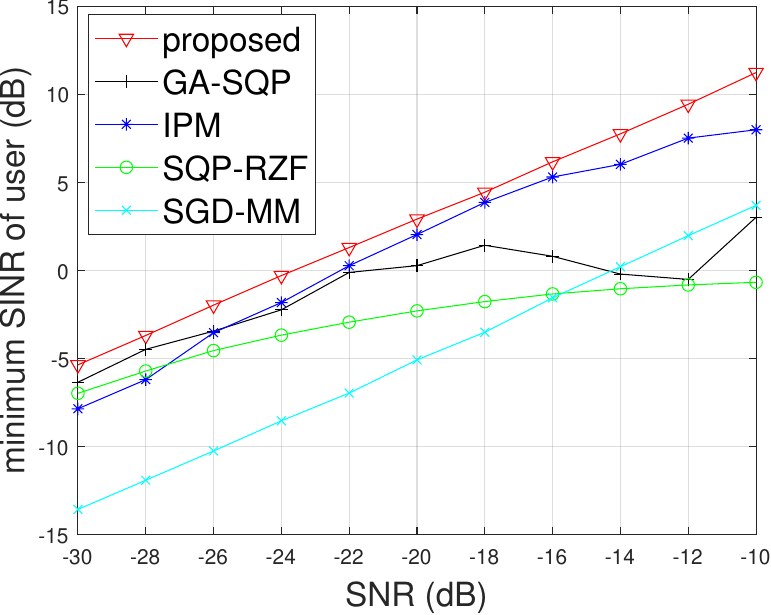}}
  \subfigure[]{
  \label{F5b}
  \includegraphics[width=0.48\columnwidth]{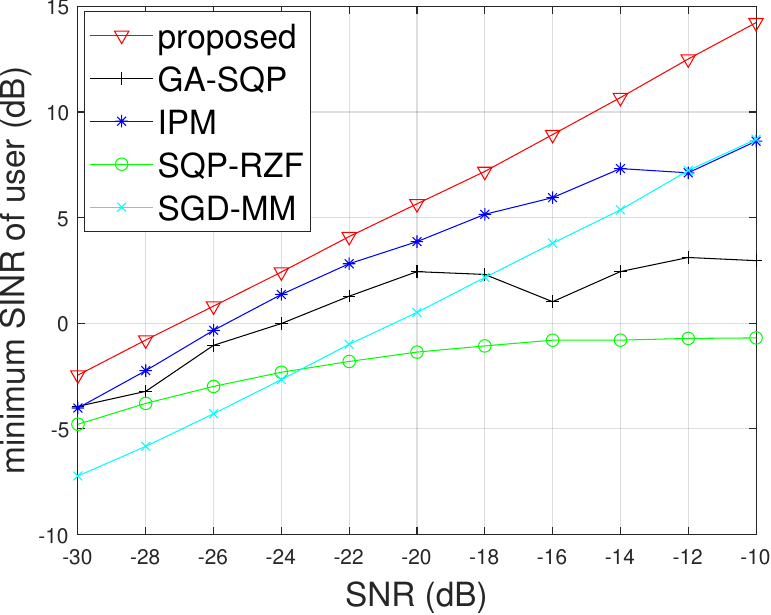}}
  \subfigure[]{
  \label{F5c}
  \includegraphics[width=0.48\columnwidth]{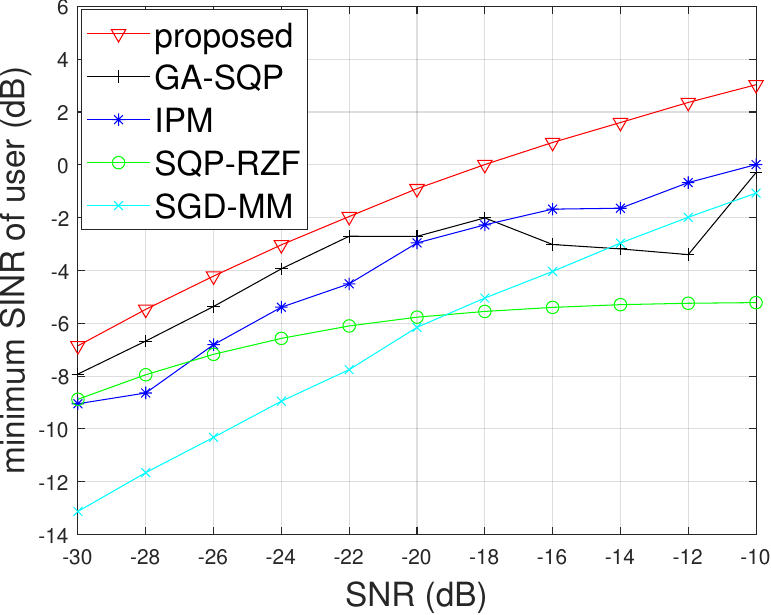}}
  \subfigure[]{
  \label{F5d}
  \includegraphics[width=0.48\columnwidth]{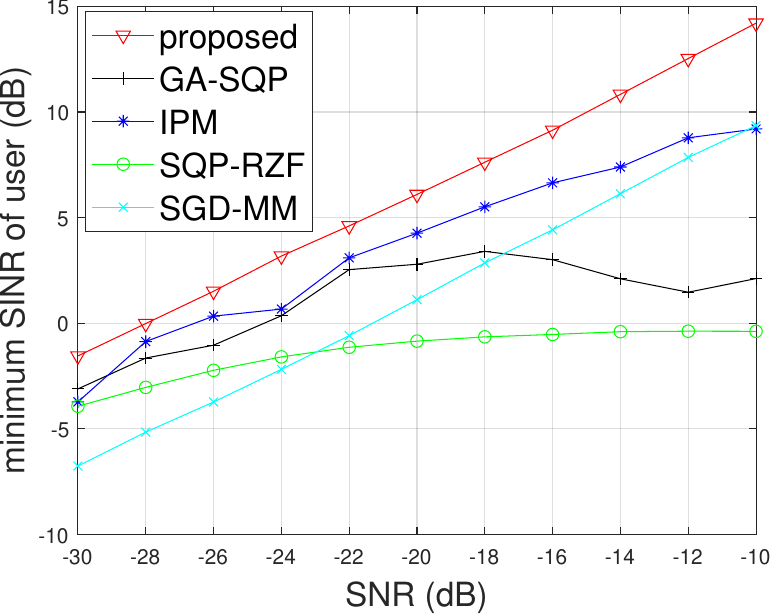}}
  \caption{Minimum SINR versus SNR: (a) $K = 2$, $S = 5$, $N = 5$; (b) $K = 4$, $S = 5$, $N = 5$; (c) $K = 4$, $S = 5$, $N = 10$; (d) $K = 4$, $S = 10$, $N = 5$.}
  \label{F5}
\end{figure}

Fig.~\ref{F5} compares the minimum user SINR versus SNR for different algorithms under different system configurations. In the smallest system, at an SNR of $-10$ dB, the proposed algorithm achieves approximately $11.3$ dB, exceeding the benchmark methods by at least $3.3$ dB. For the remaining three configurations, the corresponding gains are at least $4$ dB, $2.9$ dB, and $5$ dB, respectively. As SNR increases, the proposed algorithm consistently improves the minimum user SINR, whereas the benchmark methods exhibit slower growth, particularly SQP-RZF. This is because multiuser interference becomes increasingly dominant as noise diminishes. While conventional RZF precoding is limited by its regularized structure, the proposed algorithm jointly optimizes AP precoding and RIS phases to enhance desired signals and suppress residual interference. These results demonstrate its effectiveness in improving user fairness across different SNR levels and system scales.

\subsection{Impact of System Scale on SINR and Computational Time}

\subsubsection{Impact of the Number of RISs}
\begin{figure}[htbp]
  \centering
  \subfigure[]{
  \label{F6a}
  \includegraphics[width=0.48\columnwidth]{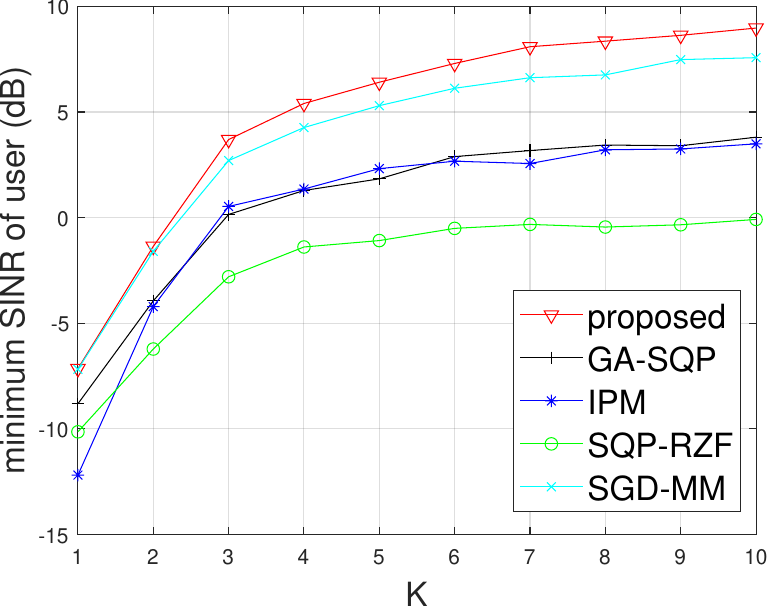}}
  \subfigure[]{
  \label{F6b}
  \includegraphics[width=0.48\columnwidth]{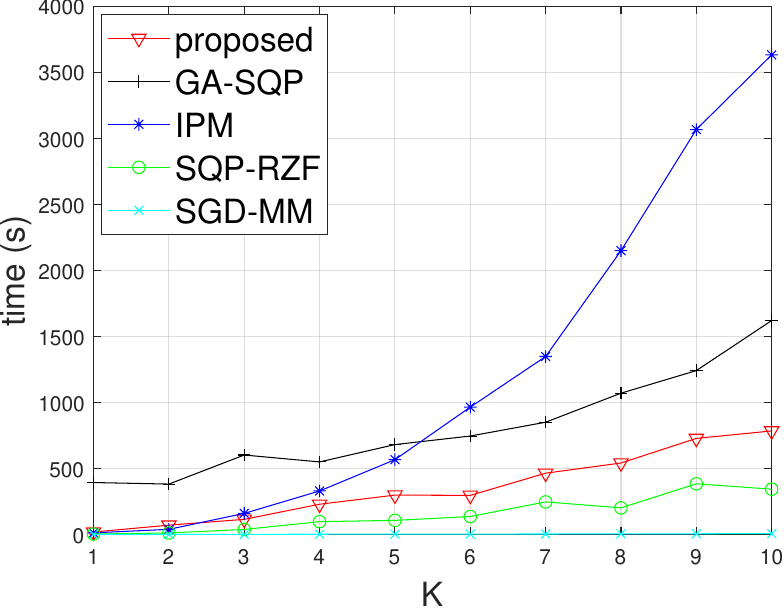}}
  \caption{Impact of the Number of RISs $K$: (a) minimum SINR of users; (b) computational time.}
  \label{F6}
\end{figure}

Fig.~\ref{F6} compares the minimum user SINR and computational time of different algorithms as the number of RISs increases. As shown in Fig.~\ref{F6a}, the proposed algorithm improves the minimum user SINR from approximately $-7.5$ dB to $9$ dB as $K$ increases from $1$ to $10$, achieving a performance gain of approximately $1.3$ dB over the benchmark algorithms. However, the SINR improvement gradually diminishes as $K$ increases, indicating a saturation trend. This is because additional RISs initially provide more reflection paths and phase optimization degrees of freedom, whereas their marginal benefits decrease as the available spatial gains approach saturation. Fig.~\ref{F6b} shows that computational time generally increases with $K$ due to the growing dimension of the phase optimization variables. At $K=10$, the proposed algorithm requires approximately $78\%$ and $52\%$ less time than IPM and GA-SQP, respectively, although it remains slower than SQP-RZF and SGD-MM. These results indicate a favorable SINR–runtime trade-off for larger RIS configurations.

\subsubsection{Impact of the Number of APs}
\begin{figure}[htbp]
  \centering
  \subfigure[]{
  \label{F7a}
  \includegraphics[width=0.48\columnwidth]{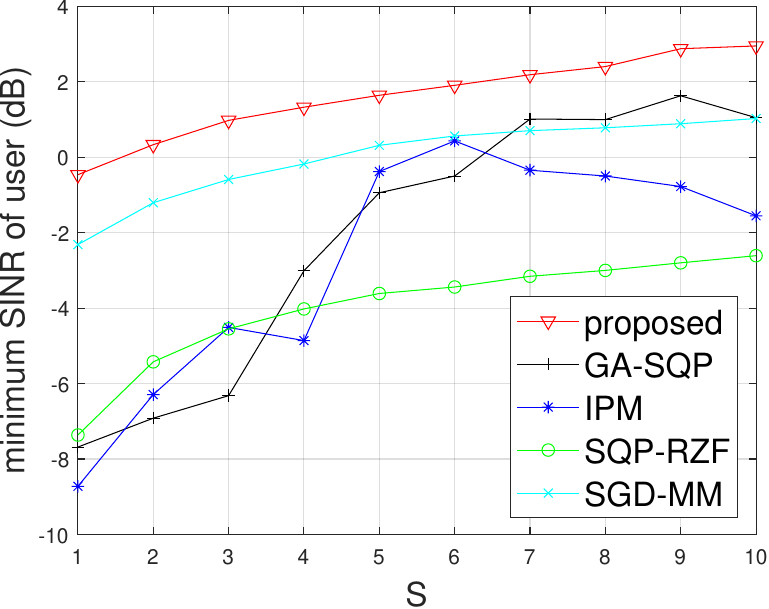}}
  \subfigure[]{
  \label{F7b}
  \includegraphics[width=0.48\columnwidth]{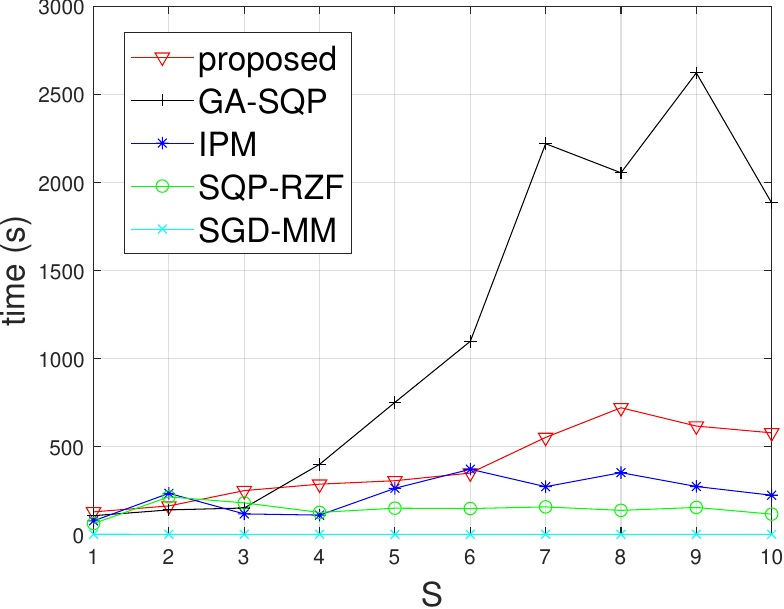}}
  \caption{Impact of the Number of APs $S$: (a) minimum SINR of users; (b) computational time.}
  \label{F7}
\end{figure}

Fig.~\ref{F7} illustrates the impact of the number of APs on the minimum user SINR and computational time. As shown in Fig.~\ref{F7a}, the proposed algorithm improves the minimum user SINR from approximately $-1.0$ dB to $2.7$ dB as $S$ increases from $1$ to $10$, with the improvement gradually approaching saturation. At $S=10$, it outperforms GA-SQP, IPM, SQP-RZF and SGD-MM by approximately $1$ dB, $4$ dB, $5$ dB and $1.1$ dB, respectively. Notably, the performance of GA-SQP and IPM deteriorates as $S$ increases, possibly due to the increased dimensionality and coupling of the nonconvex optimization problem. In contrast, the proposed algorithm effectively exploits the additional transmission degrees of freedom through joint AP precoding and RIS phase optimization. Fig.~\ref{F7b} compares the computational time under different AP configurations. At $S=10$, the proposed algorithm reduces computational time by approximately $69\%$ compared with GA-SQP, although it remains more time-consuming than IPM, SQP-RZF, and SGD-MM. Nevertheless, considering its substantial SINR gains, the proposed algorithm achieves a better overall balance between performance and computational cost in larger AP configurations.

\subsubsection{Impact of the Number of Users}

\begin{figure}[htbp]
  \centering
  \subfigure[]{
  \label{F8a}
  \includegraphics[width=0.48\columnwidth]{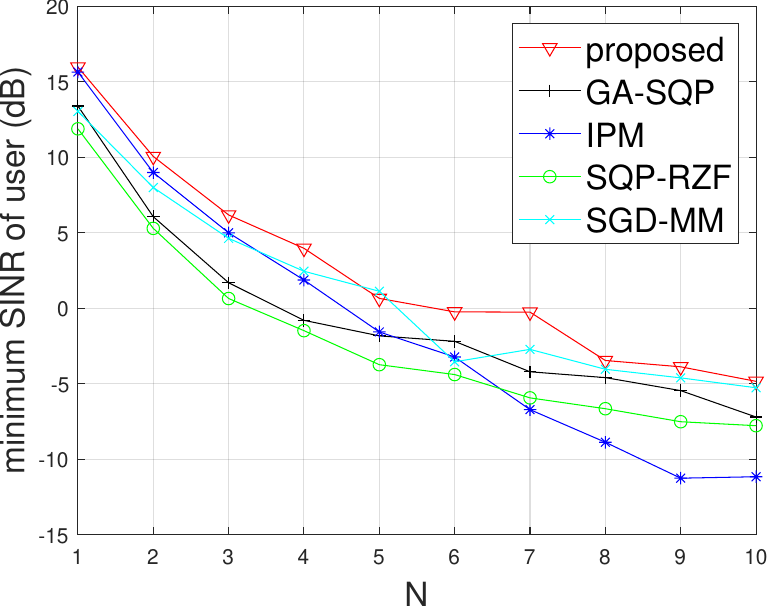}}
  \subfigure[]{
  \label{F8b}
  \includegraphics[width=0.48\columnwidth]{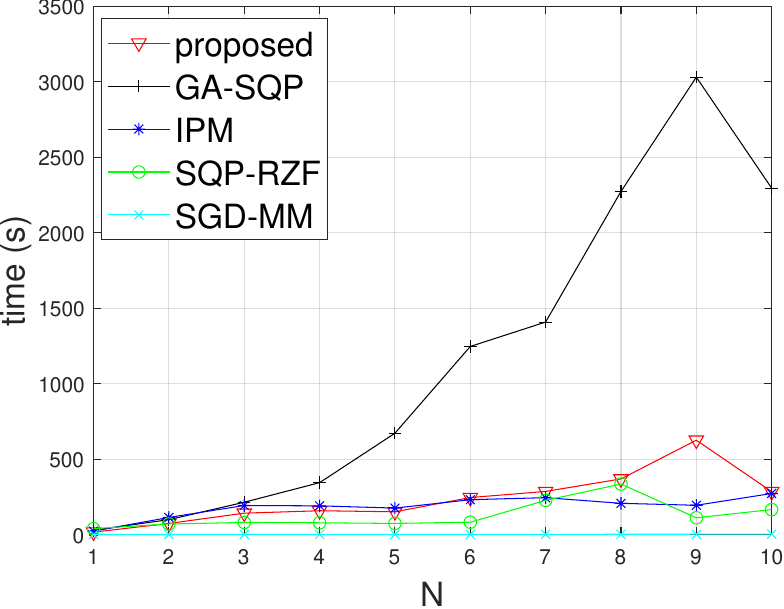}}
  \caption{Impact of the Number of Users $N$: (a) minimum SINR of users; (b) computational time.}
  \label{F8}
\end{figure}

Fig.~\ref{F8} presents the minimum user SINR and computational time versus the number of users. As shown in Fig.~\ref{F8a}, the minimum user SINR decreases significantly for all algorithms as $N$ increases from $1$ to $10$, with the proposed algorithm decreasing from approximately $16$ dB to $-5$ dB. This degradation results from increased multiuser interference and the need to allocate limited transmission resources among more users. Nevertheless, at $N=10$, the proposed algorithm still outperforms IPM and SQP-RZF by approximately $6$ dB and $3$ dB, respectively, demonstrating its effectiveness in balancing signal enhancement and interference suppression. Fig.~\ref{F8b} shows that computational time increases considerably with $N$. At $N=10$, the proposed algorithm requires approximately $88\%$ less time than GA-SQP and has a runtime comparable to IPM, although it remains higher than SQP-RZF and SGD-MM. Together with its SINR gains, these results demonstrate a favorable performance–runtime trade-off in larger multiuser systems.

\section{CONCLUSION}
This paper investigated robust transmission optimization in multi-RIS-assisted cell-free networks under uplink–downlink channel uncertainty. To address the challenges posed by non-centered channels, complex spatial correlations, and multi-link coupling, an asymptotic deterministic equivalent for the user ergodic SINR was derived using OVFP theory, thereby avoiding explicit sample-based evaluation of high-dimensional random expectations. Based on this expression, an alternating optimization algorithm was developed to jointly optimize RIS phase configurations and AP precoding matrices, employing Moreau–Yosida approximation and exponential smoothing to address the respective nonsmooth subproblems. Corresponding approximation error bounds and approximate first-order stationarity conditions were established, while objective-value convergence was ensured through a trust-region-based monotonic update mechanism under the stated regularity conditions.

Numerical results demonstrated that the derived OVFP expression closely matches Monte Carlo simulations, particularly at larger effective matrix ranks and low-to-moderate SNRs. Compared with MC-40, OVFP-based optimization achieves a minimum user SINR gain of approximately $1.5$ dB at a matrix rank of $16$. Furthermore, at an SNR of $-20$ dB and a channel perturbation strength of $1.2$, the proposed algorithm achieves a minimum user SINR of approximately $5.9$ dB for $K=6$ and $R=T=10$, outperforming GA-SQP, IPM, SQP-RZF, and SGD-MM by $3.4$ dB, $5.1$ dB, $8.2$ dB, and $1.8$ dB, respectively. Moreover, the proposed algorithm substantially reduces computational time in large system configurations while maintaining superior SINR performance. These results demonstrate the effectiveness of the proposed framework in enhancing transmission robustness and user fairness.

Future research will focus on improving the accuracy of OVFP approximations under high-SNR and strong-interference conditions, as well as developing distributed and parallel optimization strategies to reduce computational overhead in large-scale multiuser scenarios. Incorporating dynamic user association, time-varying channel statistics, and practical RIS hardware constraints also represents a promising direction for extending the proposed framework to practical wireless communication systems.
\bibliographystyle{IEEEtran}
\bibliography{reference}
\end{document}